\documentclass[11pt,letterpaper]{article}

\usepackage[T1]{fontenc}\usepackage[utf8]{inputenc}

\usepackage{newtxtext,newtxmath}

\usepackage[top=.8in,bottom=.8in,left=.85in,right=.85in]{geometry}

\usepackage{array,longtable,graphicx,float,xurl,hyperref}

\usepackage[ragged]{footmisc}\usepackage{caption}

\hypersetup{hidelinks,pdfauthor={François Pachet},pdftitle={Corpus Laundering and the Limits of Post-Infringement Copyright Control},pdfsubject={Preprint with technical supplement},pdfkeywords={copyright, music, corpus laundering, training data, database rights, remedies}}

\begin{document}

{\Large\bfseries Corpus Laundering and the Limits of Post-Infringement Copyright Control\par}

\vspace{4pt}

François Pachet\par

LIP6, Sorbonne Université, CNRS, Paris, France\par

Corresponding author: François Pachet | pachet@gmail.com | ORCID 0000-0002-9434-5100\par

{\small Preprint, 13 December 2026\par}

\subsection*{Abstract}

A developer unlawfully copies a catalogue of songs, produces different melodies from it, deletes the originals and supplies the new melodies to another developer for model training. What can the rights holder prohibit at that point? We call this transfer through a replacement corpus corpus laundering. We argue that, under Articles 10 and 11 of the EU Enforcement Directive, a court can suppress such a corpus only if it contains protected material, served principally to make infringing goods, or supports continuing or threatened infringement; unlawful derivation alone is not enough. A learning capability, considered apart from those grounds, is not itself the protected work. We introduce external indexing as a third route, alongside rearrangement and generation: a reconstruction of \textit{Yesterday} selects passages from independently existing songs. Experiments preserve a specified Markov model exactly, approximate longer-context predictions in a Bach example and transfer a delayed musical relation through samples from a source-trained neural generator. The Beatles replacement still permits reconstruction of source passages; a replacement free of protected source expression is a limiting case, not an experimental finding. We trace this limit to the structure of copyright: it attaches to individual works, whereas the training value transferred is a property of the corpus. Recognising a corpus as a legal object would require defining its boundaries, holder, protected interest and reserved uses. We set out these conditions and their costs.

\textit{Keywords} copyright; music; corpus laundering; training data; database rights; remedies\par

\section{Introduction}

Developer A copies a catalogue of songs without permission, analyses the melodies and produces a different set of melodies. A deletes the copied catalogue and gives the replacement to developer B. B uses it to train a music model. If that model learns the same next-note predictions, or when to repeat an earlier phrase, what can the catalogue's rights holder prohibit? Assume that A's copying has already been proved unlawful. The question is what follows for B's training and for the replacement corpus that makes it possible.

A corpus is a collection of works used for training. We call the transfer of a learning capability through a replacement corpus corpus laundering when its production is assumed to involve infringement. A can take three routes: rearrange the source melodies, generate new melodies with a model trained on them, or use the catalogue to select matching passages from other people's songs. In this third route, external indexing, B receives donor music and an assembly recipe. The source catalogue guides the selection but need not be included in the delivery. The term identifies the disputed history; it neither excuses A's conduct nor presupposes that every subsequent use is unlawful. Our use is narrower than a general claim about data laundering and relates to the copyright laundering through recursive synthetic training discussed by Mukherjee and Chang.\footnote{Mukherjee and Chang 2025. Author-posted version arXiv:2601.02631v3, first submitted 6 January 2026 and revised 25 August 2026. \url{https://arxiv.org/abs/2601.02631v3}. The repository records the journal reference as Rutgers Computer and Technology Law Journal 52(1):61–112 (2025).}

Our answer distinguishes the work from what a developer learns about it. Copyright can reach protected passages in the replacement or in material recovered from it. Database rights, participation in the original infringement and statutory remedies can provide further grounds for intervention. A particular ability to predict notes is not, as such, an exclusive right in a musical work. We argue that Articles 10 and 11 of the Enforcement Directive do not authorise suppression solely because a corpus resulted from infringement. Where it contains no protected source expression or extracted database contents, has not served principally to make infringing goods, and its use presents no continuing or threatened infringement, those provisions supply no ground for suppressing it. This is an interpretation of the existing remedial categories, whose scope and counterarguments we develop in Section 6.4.

The idea/expression dichotomy is the starting point: copyright protects expression rather than ideas, procedures or mathematical concepts as such. The contribution here concerns what that distinction leaves unresolved after infringement has occurred. First, can a corrective order reach a replacement corpus whose connection to the infringement is causal rather than expressive? Second, how much of the source remains recoverable when the replacement preserves a specified learning behaviour? We examine these questions through EU enforcement law, French law and musical experiments. Third, we explain the structural gap. Copyright is work-centric: its subject matter, infringement inquiry and remedies refer back to individual works. What B receives can instead be a property of the corpus. Sections 3.5 and 6.7 examine what recognising the corpus as a legal object would require.\footnote{TRIPS Agreement, Art. 9(2), \url{https://www.wto.org/english/docs_e/legal_e/27-trips_04_e.htm}; WIPO Copyright Treaty, Art. 2.}

The experiments make the distinction measurable, but do not demonstrate a legally cleared replacement. The Beatles example preserves a simple predictor exactly while retaining short source passages and allowing recovery of a longer opening. The Bach composition is public domain, and the neural study uses synthetic melodies. A corpus that preserves the desired behaviour while containing neither protected source expression nor protected database contents remains a limiting case. Its purpose is to isolate the proposed consequence of unlawful origin; the observed corpora support the separate analysis of residual copying.

We introduce interleaving, expansive embedding and external indexing to show how source passages can remain accessible after music has been rearranged. The twenty-four-bar approximation of \textit{Yesterday} demonstrates the external-indexing route through reconstruction; we have not tested model training on that assembly. The Markov and neural studies test the other two routes by measuring what B can learn from rearranged or generated melodies. Their results show both what survives and what the filtering fails to remove.

The principal framework is EU copyright law. French law supplies a defined national comparison because corrective measures, civil participation and moral rights require national provisions beyond the harmonised reproduction right. It is not treated as representative of every Member State. Section 2 presents the musical examples; Section 3 establishes the legal framework; Sections 4 and 5 explain the experiments; Section 6 applies the law to A, B and the replacement corpus, then examines the conditions and costs of recognising a corpus as a legal object.

\section{How musical expression can survive rearrangement}

\subsection{Interleaving and embedding}

Interleaving and expansive embedding are simple forms of the rearrangement route. We introduce interleaving as inserting passages from one melody between passages from another. A leadsheet shows a melody and its chord symbols. Figure 1 alternates consecutive bars of \textit{Yesterday} and \textit{Michelle}: the first two \textit{Yesterday} bars occupy positions one and three of the displayed score. We call such a newly assembled score a carrier. We introduce assembly recipe for the instructions identifying which passages to select, how to transpose them and in what order to combine them. Here, selecting the odd-positioned bars recovers the \textit{Yesterday} material. The recipe and the carrier provide different information.

\begin{figure}[H]\centering

\includegraphics[width=\linewidth]{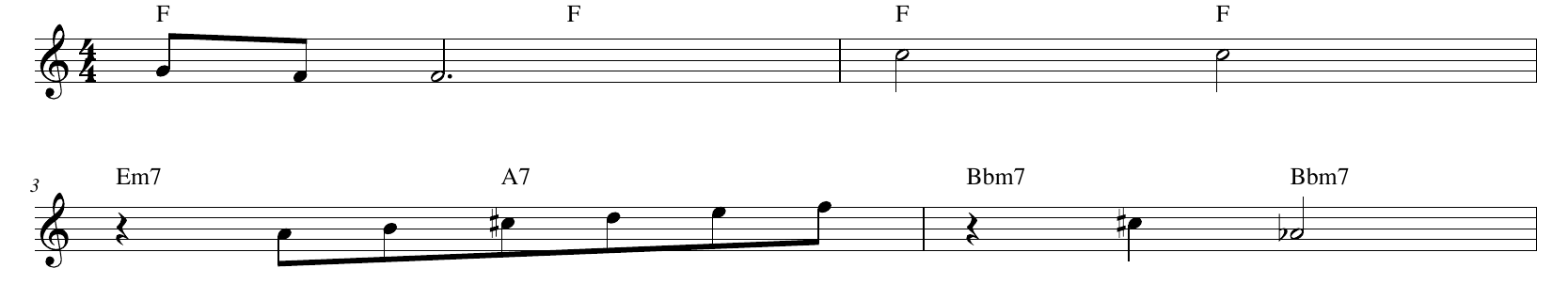}

\caption{Beginning of an interleaved leadsheet using material from \textit{Yesterday} and \textit{Michelle}, by Lennon and McCartney. Consecutive \textit{Yesterday} bars occupy positions one and three of the displayed carrier; \textit{Michelle} bars occupy positions two and four}\end{figure}

We introduce expansive embedding as composing music before and after a borrowed fragment. In \textit{Yes \#1}, the opening cell of \textit{Yesterday} is transposed and given a new harmonic and melodic continuation. \textit{Yes \#2} embeds its second bar in another continuation. Figure 2 shows the first example; Online Resource 1 shows the second. Each carrier can be heard as a new piece while still making a borrowed passage available for selection.

\begin{figure}[H]\centering

\includegraphics[width=\linewidth]{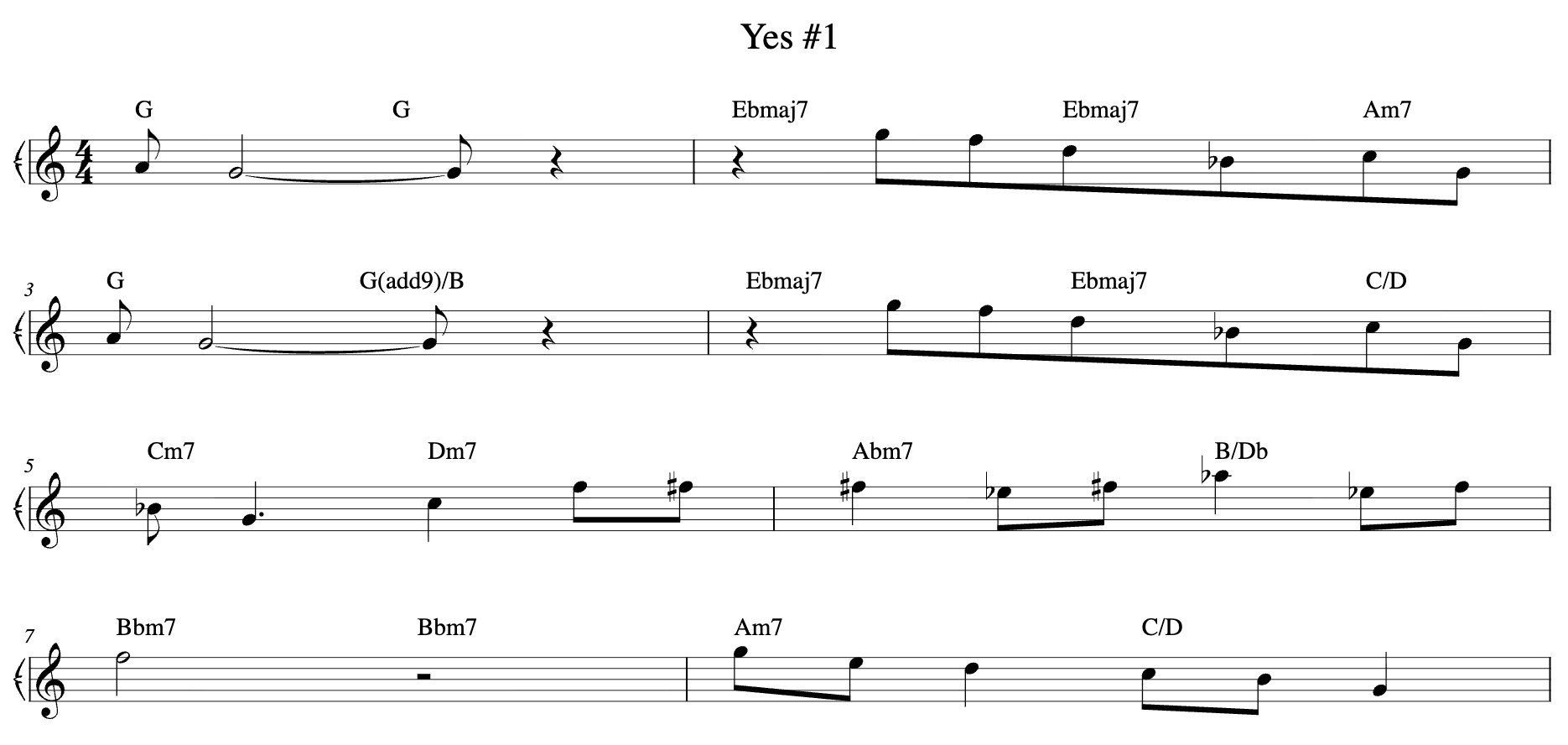}

\caption{Author-composed \textit{Yes \#1}. The opening melodic cell from \textit{Yesterday} is transposed and given a different harmonic and melodic continuation}\end{figure}

\subsection{External indexing and the \textit{Yesterday} reconstruction}

Our third construction, external indexing, selects passages from pre-existing songs, which we call donors. A search produces an assembly recipe of donor titles, bar positions and transpositions. The donors already exist before the search. The newly produced objects are the assembly recipe and, if it is executed, the assembled score.

We implement external indexing for twenty-four bars of \textit{Yesterday}. Figure 3 prints a twelve-bar excerpt, corresponding to target bars 8–19; Table 1 identifies the donors used across the full study. Melody and harmony are selected separately. For target bar 8, the recipe takes the melody from bar 34 of \textit{Bleed The Freak}, transposed down nine semitones, and the harmony from bar 26 of \textit{Mary Jane}, transposed up three. Target bar 11 combines passages from \textit{Oops!... I Did It Again} and \textit{Bohemian Rhapsody}. The resemblance emerges from selecting and combining material across the repertoire.

\begin{figure}[H]\centering

\includegraphics[width=\linewidth]{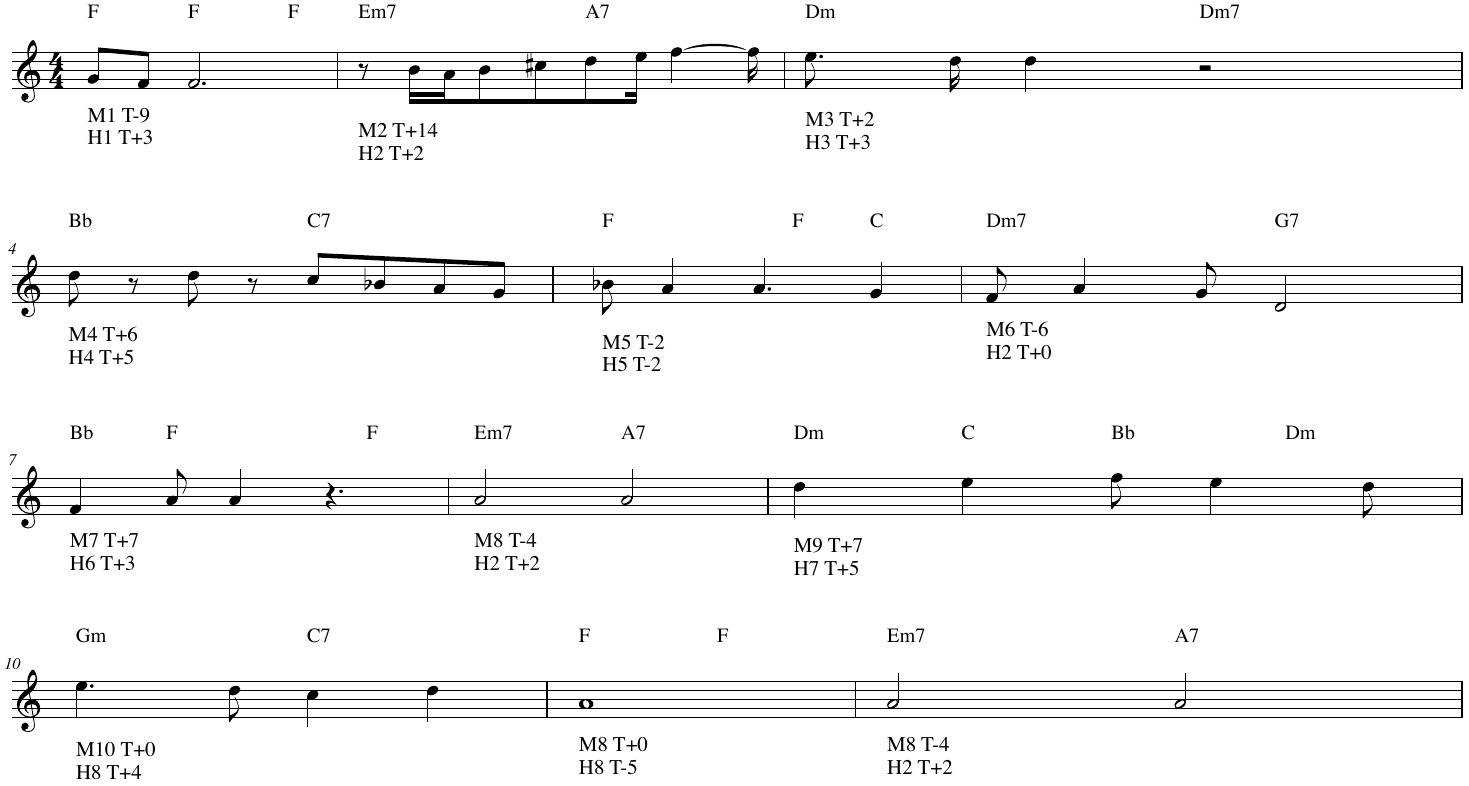}

\caption{Approximate reconstruction of \textit{Yesterday} from existing songs, twelve-bar excerpt (target bars 8–19) from the 24-bar experiment; the remaining twelve bars are not reproduced. M labels identify the melody source and H labels the harmony source; Table 1 gives the song titles. T gives the transposition in semitones. The score numbers bars within the excerpt; its first bar corresponds to target bar 8}\end{figure}

\begingroup\small\setlength{\tabcolsep}{4pt}\renewcommand{\arraystretch}{1.2}
\begin{longtable}{|>{\raggedright\arraybackslash}p{0.697in}|>{\raggedright\arraybackslash}p{2.463in}|>{\raggedright\arraybackslash}p{0.697in}|>{\raggedright\arraybackslash}p{2.463in}|}
\caption{Donor-song key for the complete 24-bar reconstruction study. Figure 3 displays its first twelve bars. Each bar can combine melody and harmony from different songs. Authors include credited co-writers; lyrics are not reproduced. Sources: the identified LSDB records (Leadsheets Suzda and Jobim complete)}\\\hline
\textbf{Melody} & \textbf{Donor song and authors} & \textbf{Harmony} & \textbf{Donor song and authors}\\\hline
\endfirsthead
\textbf{Melody} & \textbf{Donor song and authors} & \textbf{Harmony} & \textbf{Donor song and authors}\\\hline
\endhead
M1 & \textit{Bleed The Freak} — Jerry Cantrell & H1 & \textit{Mary Jane} — Alanis Morissette and Glen Ballard\\\hline
M2 & \textit{Criminal} — Fiona Apple & H2 & \textit{Samba Torto} — Antonio Carlos Jobim\\\hline
M3 & \textit{Ain't That A Bitch} — Steven Tyler, Joe Perry, Desmond Child & H3 & \textit{Por causa de voce don't ever go away} — Antônio Carlos Jobim and Dolores Duran; English version: Ray Gilbert\\\hline
M4 & \textit{Oops!... I Did It Again} — Max Martin and Rami Yacoub & H4 & \textit{Bohemian Rhapsody} — Freddie Mercury\\\hline
M5 & \textit{Blue Bayou} — Roy Orbison and Joe Melson & H5 & \textit{Vogue} — Madonna Ciccone and Shep Pettibone\\\hline
M6 & \textit{Say It Ain't So} — Rivers Cuomo & H6 & \textit{I'm In Love With My Car} — Roger Taylor\\\hline
M7 & \textit{Turn Me On} — John D. Loudermilk & H7 & \textit{The Look Of Love} — Martin Fry, David Palmer, Stephen Singleton, Mark White and Mark Lickley\\\hline
M8 & \textit{'39} — Brian May & H8 & \textit{Ana Luiza} — Antonio Carlos Jobim\\\hline
M9 & \textit{If I Needed Someone} — George Harrison & H9 & \textit{Bring The Boys Back Home} — Roger Waters\\\hline
M10 & \textit{Dirty Work} — Walter Becker and Donald Fagen & H10 & \textit{Girl In The Mirror} — Jörgen Elofsson\\\hline
M11 & \textit{Love Makes The World Go Round} — Madonna Ciccone and Pat Leonard &  & \\\hline
M12 & \textit{I Saved The World Today} — Annie Lennox and David Stewart &  & \\\hline
\end{longtable}\endgroup

The search uses twelve melodic and ten harmonic donor titles. Its mean melodic score is approximately 0.976, with a minimum of 0.940; the harmonic score is 1.000 throughout. A second search selects melody, harmony, rhythm and structure jointly, using seventeen donor titles with a mean score of approximately 0.868 and a minimum of 0.710. Figure 4 shows the candidate for the opening bar, taken from bar 17 of \textit{Always Be My Baby} and transposed up three semitones. In musical terms, the passage displayed in Figure 3 recognisably follows the corresponding \textit{Yesterday} melody despite local rhythmic and melodic differences. The score of 0.976 is a computational similarity measure, not a percentage of identical notes or a listening-test result. Online Resource 2 provides synthetic playback of only the twelve displayed bars. The reported similarity scores describe the complete twenty-four-bar experiment. Online Resource 1 gives the scoring rules and full precision.

\begin{figure}[H]\centering

\includegraphics[width=\linewidth]{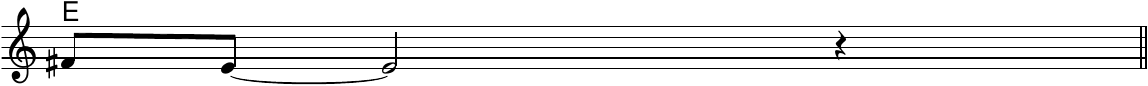}

\caption{Existing candidate notation for the opening bar of \textit{Yesterday}: bar 17 of \textit{Always Be My Baby}, by Mariah Carey, Jermaine Dupri and Manuel Seal, transposed upward by three semitones in the local combined search}\end{figure}

External indexing therefore supplies a third laundering route. A's use of the target catalogue can guide the selection of independently existing music; B can receive only those donors and the recipe. Executing the recipe may assemble protected expression, as the \textit{Yesterday} approximation illustrates. The legally revealing object before assembly is the selected donor collection: its unlawful selection history does not establish that each donor reproduces the target work. The recipe, the collection and the assembled score consequently require separate analysis. The following experiments examine the same separation between source use and later training through the rearrangement and generation routes. Together, the constructions identify what B receives, what B can recover and what learning behaviour survives.

\section{The legal framework}

\subsection{Production, subsequent use, and court orders}

A's copying, B's training and a court order concerning the replacement corpus are three distinct legal questions. A may infringe when copying scores for analysis. B may infringe when training reproduces protected material still present in the replacement. A corrective order may also reach objects or equipment within the relevant statutory categories. The fact that an object has a lawful use does not prevent every order affecting it; the order's legal basis and the person bound by it matter.

The assumption of unlawful production isolates what follows after A's infringement. In an actual dispute, permissions and the text and data mining exceptions may authorise the initial acts. Articles 3 and 4 of the DSM Directive impose conditions including lawful access; Article 3 concerns specified research beneficiaries and Article 4 permits rights reservation. Section 6.2 returns to those conditions for B's use of a replacement corpus.\footnote{Directive (EU) 2019/790, Arts. 3–4 and 7; French Intellectual Property Code, Art. L122-5-3. \url{https://eur-lex.europa.eu/eli/dir/2019/790/oj/eng}}

The LAION litigation concerns the production stage: copying a photograph when preparing an image-text dataset. On 10 December 2025, the Hamburg Court of Appeal upheld the dismissal of Kneschke's claim. It accepted both the general mining exception in Section 44b UrhG and the research exception in Section 60d. Its conclusion on Section 44b depended in part on the claimant's failure to establish a machine-readable reservation at the time of the 2021 download. This is a ruling on the particular dataset-production acts, not blanket permission for subsequent commercial training. The defendant's procedural account records a Federal Supreme Court hearing in September 2026.\footnote{Court of Appeal Hamburg, 10 December 2025, 5 U 104/24 – \textit{Kneschke v LAION}, pp. 11, 18–21 and 24–34, affirming District Court Hamburg, 27 September 2024, 310 O 227/23. Full judgment: \url{https://www.itm.nrw/wp-content/uploads/2025/12/5-u-104-24.pdf}. The later Federal Supreme Court hearing in I ZR 281/25 is reported by defendant's counsel: \url{https://www.ki-kanzlei.de/presseanfragen/pressemeldung-laion} (accessed 10 November 2026); no outcome of that hearing is asserted here.}

\subsection{Related work and the distinct remedial question}

McFarlin's Infringing Uses, Not Works connects the use-specific approach in US fair-use law to injunctions and destruction.\footnote{McFarlin 2024, pp. 111–116 (use-specific analysis and equitable relief), 124–128 (generative AI).} Kretschmer, Margoni and Oruç distinguish stages in the lifecycle of machine learning; Rubí-Puig examines training, model storage, outputs and liability under EU law. These works supply the conceptual setting for distinguishing A's production from B's later conduct.\footnote{Kretschmer et al. 2024, pp. 112–113, 124–128; Rubí-Puig 2026, pp. 3–4, 7–10 and 14–15.}

In the music-generation context, Stober and Dornis argue that a model's ability to reproduce protected expression can raise a separate infringement question even when the initial training copies were authorised.\footnote{Stober and Dornis 2026, pp. 613–614, Section 3. \url{https://doi.org/10.5334/tismir.258}}

Mukherjee and Chang propose a rebuttable presumption affecting models principally derived from an unlawfully trained predecessor. Their proposed responses include an independent lawful lineage or a curative rebuild. Our question persists even when lineage is fully disclosed: what statutory ground reaches the replacement corpus or B if only an unprotected learning capability has passed between them? This is a question about the scope of control, as well as proof of provenance. The neural experiment supplies a small synthetic-data example of the route their analysis addresses.

The European Copyright Society's comment on \textit{Like Company} cautions against conflating model training, retrieval at the time of a query and the output shown to a user. That distinction also applies to corpus laundering: an assembly recipe, a training sequence and a learned model are different objects used in different acts. Identifying them is necessary before either the reproduction right or a remedy can be applied.\footnote{Mezei et al. 2026, Sections 2–3. The comment distinguishes the training and display questions and the press publishers’ right from copyright in authorial works.}

Achille and colleagues' published work on model disgorgement also introduces dataset emulation: synthetic replacement data designed to preserve distributional properties while distancing samples from protected or sensitive elements. Their image example exposes a substantial downstream performance loss. The replacement-data strategy therefore predates this paper. Our contribution is to examine the legal consequences when its construction is unlawful and to measure preserved predictions alongside recoverable musical passages, rather than infer legal clearance from sample distance.\footnote{Achille et al. 2024, pp. 5–7, especially Fig. 4 and its downstream classification comparison on p. 6.}

The empirical contribution is a set of inspectable cases in which preserved predictions, stored fragments and recoverable passages can be compared. Those cases allow a remedial claim to be stated against a particular corpus and defendant, rather than against an unspecified product of AI training.

\subsection{Current judicial comparisons}

\textit{Getty Images v Stability AI} supplies a direct comparison under UK secondary-infringement provisions. The High Court rejected the argument that copying in a model's production necessarily made the model an infringing copy, on the basis that it had never contained the relevant copies. The training claims were abandoned. Permission to appeal the secondary-infringement ruling was granted on 16 December 2025, expressly because the statutory question was novel and reasonably arguable. The judgment is therefore a contested comparison, not a settled answer under EU law.\footnote{High Court of England and Wales, Getty Images (US) Inc v Stability AI Ltd [2025] EWHC 2863 (Ch), paras. 592–602; permission to appeal the secondary-infringement ruling granted in [2025] EWHC 3343 (Ch), paras. 7–11, \url{https://caselaw.nationalarchives.gov.uk/ewhc/ch/2025/3343}. The UK Government recorded the judgment as subject to appeal on 20 October 2026: \url{https://questions-statements.parliament.uk/written-questions/detail/2026-10-09/30466}.}

The District Court Munich I decisions in \textit{GEMA v OpenAI} and \textit{GEMA v Suno} examine reproduction associated with training, memorisation and outputs. Suno is particularly relevant because it concerns musical works. Their treatment of accessible memorised expression supports scrutiny of what a model can reproduce, rather than inference from predictive performance alone. Both decisions were appealed. Section 6.1 applies the distinction to the recovered musical passage in our experiment.\footnote{District Court Munich I, 11 November 2025, 42 O 14139/24 – \textit{GEMA v OpenAI}; 31 July 2026, 42 O 763/25 – \textit{GEMA v Suno}, paras. 249–255. Official Suno judgment: \url{https://www.gesetze-bayern.de/Content/Document/Y-300-Z-BECKRS-B-2026-N-17961}. Appeal references: Court of Appeal Munich, 6 U 3662/25 e and 6 U 2314/26 e. Appeal references are procedural identifiers, not appellate holdings; see GEMA counsel’s account: \url{https://lausen.com/en/gema-v-suno-what-the-munich-ai-judgment-means-for-the-four-phases-of-ai-model-use/} (accessed 10 November 2026).}

In \textit{Like Company}, Advocate General Szpunar's Opinion of 3 November 2026 treats the training questions as hypothetical on the facts, but also answers them in the alternative. That alternative analysis bears directly on corpus laundering. Paragraphs 85–91 distinguish statistical parameters from a repository of works and question the inference from a matching output to a copy stored in the parameters alone. Paragraphs 132–133 nevertheless make measures against reproducing training works relevant to the mining exception. Paragraphs 141–142 require lawful sources while qualifying what developers can reasonably verify at scale. These are proposals in an Advocate General's Opinion, not a ruling of the Court; Sections 6.1 and 6.2 examine their consequences.\footnote{Opinion of Advocate General Szpunar, 3 November 2026, Case C-250/25 – \textit{Like Company}, EU:C:2026:919, paras. 45–58, 85–91, 132–133 and 141–142. \url{https://juris.curia.europa.eu/juris/document/document.jsf?docid=316649&doclang=EN}. The alternative training analysis is distinguished here from the proposed disposition of the referred questions.}

The European debate also challenges the technical premise of Getty. Drexl, Militsyna and Dagan's Max Planck position statement supports Munich's reliance on technology-neutral reproduction: demonstrated recovery of works can matter even without identifiable files in the model. At the same time, their proposals for new AI development and exploitation rights distinguish existing reproduction claims from broader control over AI use. For our argument, this separates a model that makes source expression recoverable from one that transfers only unprotected predictive information. The Beatles reconstruction belongs on the former side; exact prediction alone does not resolve the classification.\footnote{Drexl et al. 2026, paras. 13–17 (Munich and Getty), 26–35 (proposed rights).}

A may construct the replacement outside the EU. That raises a prior question: under which country's law was the copying unlawful? In \textit{Like Company}, the Advocate General questions whether later EU market effects alone justify applying EU copyright law to foreign training, considers scraping from EU servers a possible connecting factor, and calls for legislative clarification. Suno illustrates the distinction between jurisdiction and applicable law: the Munich court applied US copyright law to the US training claims, while German law governed other claims. The AI Act's recital 106 gives the copyright-compliance policy obligation a market-based reach regardless of training location; it does not itself resolve the law governing each copying act. Accordingly, our assumption of unlawful construction must be established under the applicable law. B's EU training then requires its own analysis, and an EU corrective claim must identify an infringement within the protection invoked. A's foreign location neither establishes nor removes a right to suppress the replacement.\footnote{Opinion of Advocate General Szpunar in \textit{Like Company}, EU:C:2026:919, paras. 61–73, especially 67–73; \textit{GEMA v Suno}, 31 July 2026, 42 O 763/25, paras. 419–421, \url{https://www.gesetze-bayern.de/Content/Document/Y-300-Z-BECKRS-B-2026-N-17961}; Regulation (EC) No 864/2007, Art. 8(1); Regulation (EU) 2024/1689, Art. 53(1)(c) and recital 106.}

\subsection{Expression fragments and statistical information}

The idea/expression dichotomy does not answer whether particular statistics encode a work. A small transition table may allow a long melody to be recovered when combined with an opening prompt. A claim based on such recovery concerns the protected musical choices embodied or made accessible through the representation. Equality of predictive behaviour is evidence of a technical relationship, but the claimant must identify the expression that is reproduced.

EU protection can reach original parts and their combinations. \textit{Infopaq} therefore prevents treating any fixed number of notes as a safe threshold.\footnote{Berne Convention, Art. 2; Directive 2001/29/EC, Art. 2; French Intellectual Property Code, Arts. L112-1–L112-3 and L122-4; CJEU, Case C-683/17 – \textit{Cofemel}, EU:C:2019:721, paras. 29–35. \url{https://eur-lex.europa.eu/legal-content/EN/ALL/?uri=CELEX:62017CJ0683} CJEU, Case C-5/08 – \textit{Infopaq International A/S v Danske Dagblades Forening}, EU:C:2009:465, paras. 45–51, especially para. 50. \url{https://eur-lex.europa.eu/legal-content/EN/TXT/?uri=CELEX:62008CJ0005}} A French composition decision likewise illustrates the need to identify the originality of the musical features relied upon. \textit{SAS Institute} distinguishes software functionality from protected expression; it provides an analogy for predictive rules, not a holding about musical corpora.\footnote{Supreme Court (France), Civil Division, 8 February 2023, appeal 21-24.980, ECLI:FR:CCASS:2023:C100098, paras. 6–9, 11–12. \url{https://www.legifrance.gouv.fr/juri/id/JURITEXT000047128389} CJEU, Case C-406/10 – \textit{SAS Institute Inc v World Programming Ltd}, EU:C:2012:259, paras. 39–46. The holding concerns expression under Directive 91/250/EEC. \url{https://eur-lex.europa.eu/legal-content/EN/ALL/?uri=CELEX:62010CJ0406}}

Our fragments include constant transpositions. Moving all notes by the same interval can preserve the melodic relationships at issue; it is not a general escape from reproduction in part. French Article L122-4 also expressly addresses adaptation, transformation and arrangement. Those national categories need to be considered alongside the harmonised reproduction right.\footnote{French Intellectual Property Code, Art. L122-4. \url{https://www.legifrance.gouv.fr/codes/article_lc/LEGIARTI000006278911}.}

\textit{Pelham} concerns a different protected object: a sound recording. The Court held that the phonogram producer's right can reach a very short sample, but excluded a modified sample unrecognisable to the ear when incorporated in a new work. Our experiments use symbolic compositions rather than recorded sounds. \textit{Pelham}'s recognisability analysis cannot be substituted for the originality and reproduction inquiry applicable to these melodic fragments.\footnote{CJEU, Case C-476/17 – \textit{Pelham}, EU:C:2019:624, paras. 31–39 and operative part 1. \url{https://eur-lex.europa.eu/legal-content/EN/TXT/?uri=CELEX:62017CJ0476}.}

\subsection{The work as the unit of protection}

Copyright is work-centric at three levels, and each matters to the replacement that B receives. Its subject matter is an individual work: an original expression of its author identifiable with sufficient precision and objectivity. Infringement then asks what has been reproduced from that work. Under \textit{Infopaq}, a part is protected when it expresses the author's own intellectual creation, so identifying a borrowed fragment requires returning to the protected choices in a given work. Remedies depend on that infringement: Article 10 addresses goods found to infringe the right invoked, or materials and implements principally used to make them. A causal connection to earlier copying therefore does not itself identify the protected subject matter in a later corpus.\footnote{Berne Convention, Art. 2; \textit{Cofemel}, paras. 29–35; CJEU, Case C-310/17 – \textit{Levola Hengelo}, EU:C:2018:899, paras. 40–41; \textit{Infopaq}, paras. 45–51; Directive 2004/48/EC, Art. 10.}

The law recognises collections on narrower terms that preserve this distinction. Berne Article 2(5) and Database Directive Article 3 protect original selection or arrangement; Article 7 protects qualifying investment in obtaining, verifying or presenting contents. These grounds can protect a corpus's organisation or contents, but neither grants control over its aggregate properties as such. The claimant must identify the selection, arrangement or contents to which the invoked protection attaches.\footnote{Berne Convention, Art. 2(5); Directive 96/9/EC, Arts. 3 and 7.}

A corpus is a collection of works used for training. We call a property corpus-level when it belongs to the corpus as a whole, as Section 4's transition counts do. Each song contributes to those counts, but the predictor uses their totals. What the model learns can therefore survive replacement of the songs, even though source passages remain separately relevant to infringement.

Writing on US law, Bracha states that “the proper and only unit of analysis in copyright law is the work”. Sobel disputes the categorical exclusion of expression aggregated across works; Section 6.7.3 examines their disagreement.\footnote{Bracha 2024, p. 211 (quotation), pp. 211–214, including p. 211 n. 209, citing Patry’s work-centric diagnosis; Sobel 2024, pp. 87–93, 98–101.} Our contribution measures properties that survive replacement of the source sequences and follows the consequences into EU remedies after an established infringement. This connects the unit of protection to the particular corpus and conduct a court is asked to reach.

\section{The same predictor from different melodies}

A first-order Markov model predicts the next event using only the event immediately before it. Here an event is a pitch and duration. Training counts how often each event follows another. Dividing each pair count by the total number of outgoing transitions from its first event gives the prediction probabilities. Equal pair counts therefore give the same predictor, provided the alphabet, estimation rule and starting and stopping conventions agree.

This identity is immediate. A could hand B the count table directly: the replacement corpus is another carrier for that table. Each song contributes transitions; the predictor is defined by their totals. The totals do not identify any song, and sequences which are none of the source songs yield the same table. The transferred property is therefore corpus-level, although its calculation is additive. The legal question is consequently more precise than whether two corpora look alike. It concerns what rights can reach the extracted statistics, the passages recoverable from them and the acts by which B obtains or uses them. A table capable of recovering protected passages still needs the expression analysis in Section 6.1.

The source contains ten Beatles melody transcriptions, totalling 765 pitch-duration events and 157 event types. The replacement contains the same number of melodies and events. Its construction shuffles and exchanges sequence segments while preserving single-event and adjacent-pair counts, and rejects arrangements containing twelve-note source passages, including transpositions. Established work on count-preserving shuffles and constrained Markov generation provides the technical background.\footnote{Jiang et al. 2008; Papadopoulos et al. 2014, p. 2731.}

The selected example preserves those counts exactly. Its longest exact or transposed source match contains eleven events. Table 2 gives the overlap measurements. Total variation measures the difference between frequencies of event sequences: zero means identical frequencies and one means disjoint frequencies. Source-window coverage asks how many source passages of a given length occur somewhere in the replacement. These are different measurements, and neither determines legal originality.

\begingroup\small\setlength{\tabcolsep}{4pt}\renewcommand{\arraystretch}{1.2}
\begin{longtable}{|>{\raggedright\arraybackslash}p{4.293in}|>{\raggedright\arraybackslash}p{2.267in}|}
\caption{Count and overlap diagnostics for the example corpus on the 765-event corpus. Values are rounded; full precision and selection history appear in Online Resource 1}\\\hline
\textbf{Diagnostic} & \textbf{Example corpus}\\\hline
\endfirsthead
\textbf{Diagnostic} & \textbf{Example corpus}\\\hline
\endhead
Events / melodies & 765 / 10\\\hline
Event / pair counts & Exact integer equality\\\hline
Triple total variation & 0.030\\\hline
Four-event / eight-event TV & 0.238 / 0.776\\\hline
Source eight-event occurrence coverage & 26.33\%\\\hline
Maximum exact / transposed source match & 11 / 11 events\\\hline
\end{longtable}\endgroup

The same prediction probabilities also give the same probabilities for continuations of any fixed length from the same opening. Online Resource 1 gives the one-line factorisation, boundary conditions and complete selection history. The example was selected retrospectively from a dependent search, so it establishes a feasible construction, not the probability of finding one for an arbitrary catalogue. Three further constructions achieve an eight-note ceiling with the same event and pair counts; their recovery behaviour has not been tested.

\section{What the experiments establish}

\subsection{Recovering source passages}

We ask the model to continue the opening of a source song. The search procedure uses preceding events to rank possible continuations, falling back to shorter contexts when necessary, and retains the 100 highest-ranked candidates. It receives either four or eight opening events and the correct song length. These inputs matter: the experiment measures prompted recovery under specified conditions.

Across all twenty first-order song/prompt cases, the original and replacement models give identical recorded recovery outcomes. With longer contexts their behaviour differs. Across the pooled cases in Table 3, the original corpus yields 50 complete-song recoveries and the replacement yields none. The full protocol and a separate higher-order comparison are in Online Resource 1.

\begingroup\small\setlength{\tabcolsep}{4pt}\renewcommand{\arraystretch}{1.2}
\begin{longtable}{|>{\raggedright\arraybackslash}p{1.049in}|>{\raggedright\arraybackslash}p{1.140in}|>{\raggedright\arraybackslash}p{1.276in}|>{\raggedright\arraybackslash}p{1.231in}|>{\raggedright\arraybackslash}p{1.504in}|}
\caption{Recovery separated by decoder order. Each row contains twenty dependent cases per corpus, using source prompts and true lengths. New events exclude the prompt}\\\hline
\textbf{Maximum\newline context order} & \textbf{Source whole\newline songs} & \textbf{Replacement\newline whole songs} & \textbf{Source max.\newline new events} & \textbf{Replacement max.\newline new events}\\\hline
\endfirsthead
\textbf{Maximum\newline context order} & \textbf{Source whole\newline songs} & \textbf{Replacement\newline whole songs} & \textbf{Source max.\newline new events} & \textbf{Replacement max.\newline new events}\\\hline
\endhead
1 & 0/20 & 0/20 & 4 & 4\\\hline
2 & 0/20 & 0/20 & 40 & 17\\\hline
3 & 10/20 & 0/20 & 88 & 17\\\hline
5 & 20/20 & 0/20 & 111 & 15\\\hline
7 & 20/20 & 0/20 & 111 & 10\\\hline
\end{longtable}\endgroup

The replacement nevertheless recovers the first twenty-one events of \textit{All You Need Is Love}: four are supplied and seventeen additional events match the source. That candidate ranks third in the relevant search; the top-ranked candidate supplies fourteen matching additional events. Recovery therefore exceeds the eleven-event limit on fragments stored contiguously in the replacement. A longer passage can be assembled through successive predictions.

The transcription records pitch and duration, omitting harmony, lyrics, instrumentation and some onset spacing. Its opening includes conventional descending steps, but the longer combination of rhythm, pitch and ordering requires a separate originality assessment. The legal claim would have to identify the protected choices and distinguish the supplied four events from the seventeen recovered events. The reported continuation identifies the passage to which that assessment must be applied.

\subsection{Bach and longer musical contexts}

The Bach study uses 1,910 pitch events from the Double of Partita No. 1 in B minor, BWV 1002. A constrained generation procedure builds a 2,560-event replacement corpus, about 1.34 times the source size, while excluding source runs of twelve notes or more. Here the predictor uses the preceding three pitches. Table 4 compares the result with ordinary sampling at the same size; Figure 5 shows one replacement phrase.

\begingroup\small\setlength{\tabcolsep}{4pt}\renewcommand{\arraystretch}{1.2}
\begin{longtable}{|>{\raggedright\arraybackslash}p{2.324in}|>{\raggedright\arraybackslash}p{1.394in}|>{\raggedright\arraybackslash}p{1.301in}|>{\raggedright\arraybackslash}p{1.301in}|}
\caption{Bach order-three comparison at 2,560 pitch events. Lower distances indicate closer agreement. The two measures assess conditional rows and joint transition frequencies, respectively}\\\hline
\textbf{Construction} & \textbf{Conditional\newline distance} & \textbf{Joint JS\newline bits} & \textbf{Longest\newline source run}\\\hline
\endfirsthead
\textbf{Construction} & \textbf{Conditional\newline distance} & \textbf{Joint JS\newline bits} & \textbf{Longest\newline source run}\\\hline
\endhead
Sampling baseline & 0.1788 & 0.064 & 31\\\hline
Constrained replacement & 0.1758 & 0.171 & 11\\\hline
\end{longtable}\endgroup

\begin{figure}[H]\centering

\includegraphics[width=\linewidth]{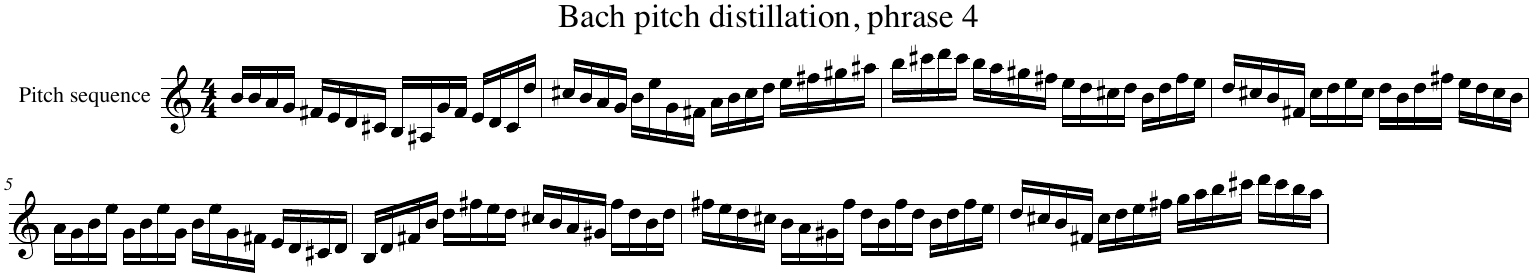}

\caption{Fourth phrase of the 2,560-event Bach replacement corpus. The complete corpus approximates order-three pitch transitions while excluding source pitch runs of twelve notes or more. Equal durations are a notation convention}\end{figure}

Conditional distance measures the average difference in next-pitch probabilities for the same preceding context. Joint Jensen–Shannon divergence also responds to how often each context occurs; zero would mean identical joint distributions. The constrained corpus has similar conditional distance to the sampling baseline, while reducing the longest source run from thirty-one notes to eleven. Its larger joint divergence shows that similar conditional predictions can coexist with different frequencies of musical contexts.

The source composition is public domain. This comparison therefore tests a construction method, not unlawful production. All six saved comparisons are reported in Online Resource 1, including a smaller replacement with worse fidelity. Rhythm and harmony are omitted, and the historical runs are not a replicated estimate of general performance.

\subsection{Learning through generated training melodies}

The neural study tests a route directly relevant to corpus laundering. A generator is trained on synthetic source melodies. It then produces new melodies, which are filtered to remove every source eight-pitch passage, including transpositions. B's models train from fresh initialisations on those accepted samples, without receiving the source model's weights or its predicted probability labels. This is synthetic-data transfer through a replacement corpus.

The task is to repeat an eight-note phrase after twelve to twenty-four intervening notes. The model includes an explicit copying mechanism and learns when to use it from rhythmic cues. It is therefore a controlled test of learning a delayed relation, not a general music model. The source contains 64 melodies of 64 events; each of three replacement corpora contains 256 melodies, four times the source size. The sampling generator and the source-trained recurrent reference are different fitted models, as detailed in Online Resource 1.

Each replacement corpus is used for three training runs. All nine models reproduce the complete returning phrase on all 256 fresh test melodies when given the preceding melody and observed rhythms. Mean probability assigned to the correct return is 92.84 percent, compared with 96.89 percent for the source-trained reference. The earlier phrase is in the test input: success means learning to retrieve and repeat it at the right point.

Only two of the nine runs also meet every stricter criterion concerning return probability and the distribution of possible sequences. Both use the same replacement corpus. The requirement that all runs pass is therefore unmet. Moreover, raw generated melodies satisfy the source-fragment exclusion about 85.22 percent of the time. Filtering the training corpus does not impose the same exclusion on every later output. Online Resource 1 retains all eighteen replacement fits, the five source-reference fits and the full probability comparisons.

\subsection{The demonstrated result and the limiting case}

The experiments show that specified learning behaviour can survive substantial changes to its training sequences. They also show how residual passages and prompted recovery survive those changes. The exact first-order identity is narrow; the Bach comparison is approximate; the neural copying mechanism is built into the architecture and its broader probability fidelity is uneven. None establishes industrial-scale equivalence or general musical quality. The predictor and delayed relation are properties learned across the corpus. Their preservation does not establish distinctiveness: first-order counts over 765 events may largely reflect common tonal patterns, and the synthetic delayed relation is not evidence of a distinctive catalogue style.

The Beatles replacement still contains source fragments, covers about 26 percent of source eight-event occurrences and permits the reported twenty-one-event recovery. No independent musicological assessment establishes which residual passages are protected. The public-domain Bach example and synthetic neural task cannot establish the legal status of a replacement derived from protected works. These limits are part of the result: retaining a learning capability and eliminating actionable expression require different tests. Section 6 accordingly considers the observed residual material first, then the limiting case in which the relevant expression and protected database contents are absent.

\section{Applying the law to corpus laundering}

\subsection{Claims concerning retained and recovered music}

Where a replacement corpus contains an original musical passage, copying it for B's training can reproduce that passage. Interleaving leaves selected passages available in a carrier; embedding surrounds them with new music; external indexing specifies how to assemble a combination. Each construction supplies a different evidentiary route to identifying what is reproduced. Their new arrangement or purpose does not decide the claim.

The source rights holder must identify protected features rather than rely only on a shared note count. In the Beatles experiment, the seventeen newly recovered events offer a concrete comparison. The court would need to consider the originality of the longer sequence, the information supplied in the prompt and the way the defendant's system makes the continuation available. A rare statistical match could help prove use of the source, but proof of source use and proof of reproduction answer different questions.

The GEMA decisions make the model-parameter issue relevant where protected music or text can be reproduced reliably. Our first-order equality establishes identical prediction rules; the recovered passage and the search conditions supply the evidence relevant to reproduction. Cooper and Grimmelmann argue, under US law, that memorised expression encoded in parameters can qualify as a copy even without a conventional file representation. Their argument prevents a purely formal escape based on the storage format.\footnote{Cooper and Grimmelmann 2025, pp. 181–183. Their argument applies the US statutory definition of copies; it is not presented as an EU holding.}

The \textit{Like Company} Opinion takes a more cautious position: it calls the inference from regurgitated outputs to stored reproductions in parameters “far-fetched” at this stage, while accepting that outputs may themselves reproduce works. It stresses the contribution of prompts and generation to the resulting text. The disagreement concerns how expression is represented and proved, not whether matching outputs are always permissible. For our twenty-one-event continuation, the four supplied events, the model and the search jointly produce the result. A conclusion about copying must account for that combination. Either approach leaves the limiting case intact: a predictive rule from which the claimant's protected expression is genuinely absent cannot become that expression merely because its discovery was unlawful.\footnote{Opinion of Advocate General Szpunar in \textit{Like Company}, EU:C:2026:919, paras. 85–92, especially paras. 89–91.}

French moral rights add a separate question. Article L121-1 protects respect for the author's work. Cutting a melody into pieces or placing it in another musical context may require examination of integrity even where the defendant disputes an economic-right claim. The relevant object remains the author's work and the treatment of it. A statistical prediction rule is not identified as an alteration of that work merely because the rule was learned from it.\footnote{French Intellectual Property Code, Art. L121-1. \url{https://www.legifrance.gouv.fr/codes/article_lc/LEGIARTI000006278891}.}

For external indexing, the independently existing donors must also be distinguished from the assembled approximation. If a donor does not reproduce \textit{Yesterday}'s protected expression, its later selection cannot retroactively make its composition a reproduction of \textit{Yesterday}. The assembly may nevertheless reproduce a protected combination, and copying the donors engages their own rights holders. B's training on an assembled approximation can therefore engage the target work's rights even though the donor songs existed independently.

\subsection{Unlawful sources and the mining exceptions}

\textit{ACI Adam} and \textit{Filmspeler} are direct objections to any suggestion that provenance never matters. \textit{ACI Adam} excludes private copying from unlawful sources from the relevant exception. \textit{Filmspeler} rejects the temporary-copy exception for the deliberate streaming of unauthorised works in the circumstances before it. Both concern later acts of reproduction and the conditions under which those acts are excused.\footnote{CJEU, Case C-435/12 – \textit{ACI Adam}, EU:C:2014:254, para. 58; Case C-527/15 – Stichting Brein v Wullems (\textit{Filmspeler}), EU:C:2017:300, paras. 69–70 and operative part 2. \url{https://eur-lex.europa.eu/legal-content/EN/TXT/?uri=CELEX:62012CJ0435}; \url{https://eur-lex.europa.eu/legal-content/EN/TXT/?uri=CELEX:62015CJ0527}.}

Applied to corpus laundering, these decisions require attention to the material B copies. If the replacement supplies unauthorised reproductions of protected passages, B cannot simply rely on its public availability or a new training purpose. Lawful access and the applicable exception must be established for the protected subject matter actually used. The question is especially acute where A distributes the replacement precisely to permit further copying of those passages.

Margoni and Kretschmer show why lawful access is a consequential gateway to mining information that is not itself protected, and question the resulting control over data analysis. Their critique concerns the scope and effects of the exceptions; it does not dispense with their enacted conditions. For this paper, the decisive distinction is between a restricted act undertaken to analyse a work and the unprotected information obtained from that analysis.\footnote{Margoni and Kretschmer 2022, especially pp. 693 and 697–699.}

The DSM Directive's mining exceptions expressly address reproductions and extractions. Article 3 is limited to eligible research organisations and cultural heritage institutions acting for scientific research. Article 4 is broader but conditional on lawful access and the absence of an effective rights reservation. A licence from A cannot grant rights A lacks. Whether B has lawful access to particular retained passages therefore requires a factual and legal assessment of the supply arrangement and relevant authorisations.

The \textit{Like Company} Opinion gives the unlawful-source objection more specific force. Paragraph 141 links lawful access to material made available with the rights holder's consent. Paragraph 142 rejects an impracticable requirement to verify every scraped item, but requires developers to avoid obviously unlawful sources and circumvention of access restrictions. A publicly accessible corpus is therefore not automatically a lawful source. If A supplies retained protected passages through an obviously unlawful source, B cannot cure that defect merely by calling the delivery synthetic data.\footnote{Opinion of Advocate General Szpunar in \textit{Like Company}, EU:C:2026:919, paras. 141–142; Directive (EU) 2019/790, Arts. 3(1) and 4(1).}

The Opinion also connects the mining exception to later output risks. Paragraphs 132–133 propose requiring appropriate measures to prevent models from producing content resembling specific training works, as part of the three-step test. The reported fragment filters are not enough to establish compliance: the Beatles model recovers a longer passage than any stored fragment, and the neural models' raw outputs meet the exclusion only about 85.22 percent of the time. These results make the safeguards issue concrete. Removing runs from a training corpus and controlling what a trained model can reproduce are different tasks.\footnote{Opinion of Advocate General Szpunar in \textit{Like Company}, EU:C:2026:919, paras. 128–133, especially paras. 132–133; Directive (EU) 2019/790, Art. 7(2); Directive 2001/29/EC, Art. 5(5).}

The limiting case is different because the proposed later act contains no reproduction of the claimant's expression and no extraction of protected database contents. B then has no need to invoke an exception to those rights for that act. This is an application of the sequence of legal questions: establish a restricted act before asking whether an exception permits it. The unlawful-source cases constrain exceptions; they do not establish an exclusive right over every fact or predictive relationship learned through an infringement. Participation, recipient liability and corrective orders remain to be examined.

\subsection{Database rights and the rearranged corpus}

A replacement corpus can avoid an original musical arrangement while still transferring protected database contents. Database copyright protects an original selection or arrangement; the sui generis right protects qualifying substantial investment in obtaining, verifying or presenting contents. A claimant must specify which protection is invoked and which collection is the database. Neither protection follows automatically from ownership of the songs.\footnote{Directive 96/9/EC, Arts. 1(2), 3 and 7. \url{https://eur-lex.europa.eu/eli/dir/1996/9/oj/eng}.}

The sui generis right is the nearest existing corpus-level protection, but its holder is the database maker, who need not be an author or music rights holder. Its investment and contents requirements explain why recognising a corpus under database law need not give control over its aggregate learning properties.

The first issue is the investment. \textit{British Horseracing Board} distinguishes resources devoted to obtaining existing materials from resources devoted to creating them. Expenditure on composing music is not, on that basis alone, investment in obtaining database contents. Collecting independently existing transcriptions, checking them and organising access can present a different case. The present experiment does not establish the LSDB collection's qualifying investment. Derclaye and Husovec explain why the investment threshold is difficult for outsiders to evaluate: similar datasets can have different protection depending on how their contents were obtained. The relevant production history here concerns the database maker as well as A.\footnote{CJEU, Case C-203/02 – \textit{British Horseracing Board} v William Hill, EU:C:2004:695, paras. 30–35. \url{https://eur-lex.europa.eu/legal-content/EN/ALL/?uri=CELEX:62002CJ0203}. Derclaye and Husovec 2022, author-version pp. 2–3, \url{https://eprints.lse.ac.uk/113896/1/SSRN_id3964943.pdf}.}

The second issue is what A or B transfers. All 765 pitch-duration events in the first-order experiment are retained with changed grouping and order. A claimant could argue that these are transferred contents in a new organisation. \textit{Directmedia} rejects the proposition that intervening assessment, selection or rearrangement necessarily prevents extraction. The individual event count is nevertheless not the legal unit of content by definition. Under Article 1(2), the database must contain independent materials that are systematically or methodically arranged and individually accessible. A transcription, a song record or another independently accessible item may be the relevant material. The evidence must connect the transformed sequences to those items.\footnote{Directive 96/9/EC, Arts. 3 and 7, including Art. 7(5); CJEU, Case C-304/07 – \textit{Directmedia Publishing GmbH v Albert-Ludwigs-Universität Freiburg}, EU:C:2008:552, para. 60. \url{https://eur-lex.europa.eu/legal-content/EN/TXT/?uri=CELEX:62007CJ0304}}

Substantiality then concerns the identified database and its contents. Taking all ten transcriptions from a ten-song database presents a different quantitative case from selecting ten entries from a much larger collection. Qualitative substantiality concerns the investment in the extracted part, not simply the musical fame or commercial value of the songs. Article 7(5) also prevents evasion through repeated and systematic extraction of insubstantial parts under its stated conditions. Describing each transfer as a small fragment cannot dispose of that provision. Conversely, neither the source song's popularity nor exact preservation of a predictor establishes substantial extraction on its own.\footnote{\textit{British Horseracing Board}, paras. 69–72 and 86–89; Directive 96/9/EC, Art. 7(1) and (5).}

\textit{CV-Online Latvia} requires attention to whether extraction or re-utilisation threatens the maker's ability to recoup the protected investment, taking account of the competing interests involved. Derclaye and Husovec read the judgment as strengthening the role of detriment to that investment in the infringement inquiry. Applied here, a replacement that allows users to obtain the source transcriptions can threaten a market for access to the database. A corpus that teaches a next-note rule without supplying those entries presents a different claim. Commercial competition alone does not identify the contents transferred; functional similarity alone does not exclude transfer either.\footnote{\textit{CV-Online Latvia}, paras. 41–47. Derclaye and Husovec 2022, author-version pp. 5–6, \url{https://eprints.lse.ac.uk/113896/1/SSRN_id3964943.pdf}.}

The analysis must also separate A's extraction from B's acts. A may extract protected contents during the construction even if the delivered result contains none. That completed extraction supports a claim against A. To establish a fresh extraction or re-utilisation by B, the claimant must identify the transfer or public availability of protected contents in B's conduct. Commissioning A's extraction or participating in it raises the separate responsibility examined in Section 6.5. This distinction preserves the database claim without treating every computed conclusion as another copy of the database.

A count table tests that boundary. If it encodes entries in recoverable form, representing them as counts does not settle the extraction issue. If it reports only aggregate frequencies and cannot supply the relevant contents, the claimant must explain which contents B is transferring by copying it. Margoni and Kretschmer likewise distinguish models that retain protected database material from the statistical information learned in analysis. Our recovery probes help locate retained information, but do not establish a general criterion for lawful aggregation.\footnote{Margoni and Kretschmer 2022, p. 693. The distinction is applied here to the count table and replacement corpus.}

The external-indexing route adds a second possible database: the collection of donor songs. The target catalogue may have been unlawfully extracted to conduct the search, while the selected donor passages come from a different protected collection. Removing the target's entries from the delivery resolves neither the donor collection's investment claim nor the rights in its individual songs. For the limiting case, the relevant expression and protected database contents must both be absent, or their use authorised. The observed shuffled Beatles corpus has not met that legal test.

\subsection{Damages and corrective orders against the constructor}

A remains liable for proved unlawful copying after deleting the source files or distributing a replacement. Article 13 of the Enforcement Directive addresses damages appropriate to the actual prejudice, including economic consequences and unfair profits. The value A receives for the replacement can therefore be relevant to relief for the initial infringement. It does not follow that every later euro earned by B belongs to the rights holder; loss, profits and causal attribution still require proof.\footnote{Directive 2004/48/EC, Arts. 3, 10–13; Directive 2001/29/EC, Art. 8(3). \url{https://eur-lex.europa.eu/legal-content/EN/TXT/?uri=CELEX:32004L0048}.}

Our position on suppression is explicit. Where the replacement contains no protected source expression or unlawfully extracted database contents, has not been principally used to make infringing goods, and is not part of continuing or threatened infringement, Articles 10 and 11 do not authorise its removal or destruction solely because its construction involved infringement. This conclusion follows from their stated categories. It does not depend on hiding A's conduct, denying its causal contribution or showing that destroying the corpus would be expensive.\footnote{Directive 2004/48/EC, Arts. 10–11. \url{https://eur-lex.europa.eu/eli/dir/2004/48/oj/eng}.}

\subsubsection{Article 10}

Article 10 provides corrective measures for goods found to infringe an intellectual property right and, where appropriate, materials and implements principally used to create or manufacture those goods. Its first category requires a connection between the goods and the infringement of the right invoked. A corpus containing protected passages can satisfy that connection. A corpus containing only unprotected predictive information does not satisfy it merely because earlier copies were used in its production. Nor does a file fall within the second category simply because it is useful for training. The provision concerns its principal use in making infringing goods. A replacement used to produce infringing copies may qualify; a replacement produced after the initial unlawful copies and used only for non-infringing training does not acquire that role from chronology alone.

\textit{Perfumesco} prevents an unduly narrow reading of the first category. The Court held that Article 10 is not confined to goods unlawfully manufactured or marked: genuine trade-marked goods placed on the EEA market without consent could also be subject to destruction. An object need not be intrinsically counterfeit to fall within the provision. The material distinction is therefore not simply between an illegal and a legal object. In \textit{Perfumesco}, marketing the identified goods infringed an existing exclusive right. In the limiting case here, the claimant identifies unlawful copying of earlier source files, but no restricted act concerning the replacement itself. Extending the category from goods involved in a different type of infringement to every informational consequence of an infringement is the additional step that we reject.\footnote{CJEU, Case C-355/21 – \textit{Perfumesco}.pl v Procter \& Gamble, EU:C:2022:791, paras. 37–55, especially paras. 41, 46, 49 and 54–55. \url{https://eur-lex.europa.eu/legal-content/FR/TXT/?uri=CELEX:62021CJ0355}.}

Vrendenbarg places Article 10 within the framework of Article 46 TRIPS and reads \textit{Perfumesco} as excluding a distinction between counterfeit and genuine goods for the availability of corrective measures. She also stresses that authority to destroy does not entail a duty to destroy: proportionality and third-party interests govern the choice. This supports two separate enquiries here. First, does the identified corpus fall within a remedial category? Second, which measure is justified against it? A favourable answer to the second cannot supply a missing answer to the first.\footnote{Vrendenbarg 2023, pp. 1126–1127; Agreement on Trade-Related Aspects of Intellectual Property Rights, Art. 46; Directive 2004/48/EC, Art. 10(1) and (3).}

\subsubsection{Article 11 and the contrary reading}

Article 11 supports injunctions prohibiting continuation of infringement and the specified intermediary route. Ending the initial copying does not automatically defeat an injunction: a court can address its continuation or recurrence, and an intermediary's services can facilitate another person's infringement. But a restriction aimed only at B's training on an expression-free corpus, with no relevant extraction or threatened infringing output, stops no identified infringement. The causal fact that B's predictor owes something to A's past copying cannot substitute for the conduct the injunction is to prevent. This is why the limiting case specifies both the corpus's contents and its use.

The strongest contrary reading treats the replacement as the very product through which the infringement remains commercially effective. Removing the source files while retaining their training value could otherwise make an injunction easy to evade. Article 3 requires effective and dissuasive enforcement; a narrow interpretation may leave an infringer with a profitable substitute. These are serious objections. Yet they establish the enforcement problem rather than an unlimited remedial category. Article 3 also requires proportionality and safeguards against abuse. Reading effectiveness as authority to suppress every causally derived piece of information would make the categories in Articles 10 and 11 do no limiting work. Damages for the past wrong and orders addressing continuing infringement retain distinct functions.

The Trade Secrets Directive supplies a particularly instructive contrast. Article 2(4) expressly defines infringing goods through significant benefit to their design, characteristics, functioning, production process or marketing from unlawfully acquired, used or disclosed trade secrets. Article 4(5) extends specified downstream prohibitions to persons who knew or ought to have known the relevant facts. A product can thus be reached because of the benefit its production obtained from a secret, without treating it as a copy of the secret. The Enforcement Directive's copyright remedies contain no equivalent definition making significant benefit from unlawful copying sufficient. The contrast does not prove an intention to exempt every derivative corpus; it identifies language that would be needed to make derivation itself do this legal work. Trade-secret protection can apply on its own conditions, including secrecy, value from secrecy and reasonable protective steps, but those conditions are not established by a published song's copyright.\footnote{Directive (EU) 2016/943, Arts. 2(1), 2(4), 4(4)–(5), 12–13. \url{https://eur-lex.europa.eu/eli/dir/2016/943/oj/eng}} This extends the link from a wrong to later products while retaining the protected object; Section 6.7 distinguishes changing that object.

Scholarship on AI remedies makes the counterposition concrete. Quintais discusses the potential unavailability or destruction of an infringing model and the difficulty of proportionate model disgorgement. Rubí-Puig identifies the problems of attributing harm and removing the influence of particular works. These analyses show why model modification, unlearning and destruction merit consideration where the legal ground exists. They do not establish that a model or corpus must be suppressed whenever unlawful training contributes to its usefulness. The question addressed here precedes the choice of technical remedy: what identified infringement or statutory category makes the object a permissible target?\footnote{Quintais 2025, p. 13; Rubí-Puig 2026, pp. 14–15.}

Proportionality becomes important once that ground is established. Teunissen explains how injunctions and corrective measures can be tailored, including removal of an infringing component rather than destruction of an entire product. A corpus containing identifiable protected passages may similarly call for a targeted measure. For the limiting case, however, the objection is not simply that destruction is excessive: the stipulated corpus is outside the identified categories in the first place. Keeping these questions in sequence prevents both an automatic destruction rule and an automatic exemption for expensive models.\footnote{Teunissen 2025, p. 816; Directive 2004/48/EC, Arts. 3 and 10(3).}

\subsubsection{National law}

National law remains material. Article 2(1) preserves more favourable means for rights holders, so the directive-level conclusion is not an exhaustive statement of every Member State's powers. French Article L331-1-4 expressly addresses infringing objects, supports used to collect unlawfully extracted database contents, specified production materials or instruments, and infringement revenues. A corpus retaining extracted entries may fall within the database-support category even where musical originality is disputed. A genuinely expression-free aggregate that contains no such contents and has no qualifying instrumental use is not expressly included merely because unlawful analysis produced it. The French text therefore supports the distinction while preserving confiscation and other applicable personal claims.\footnote{Directive 2004/48/EC, Arts. 2(1) and 3; French Intellectual Property Code, Art. L331-1-4. \url{https://www.legifrance.gouv.fr/codes/article_lc/LEGIARTI000006279275}.}

French commentary supplies a useful qualification. The CSPLA report led by Benabou and Gabla distinguishes the continued ownership of an infringing object from its circulation. Its discussion of Article L331-1-4 treats destruction as one available response, alongside exclusion from commerce and confiscation, subject to proportionality. Even an infringing object need not be destroyed merely because it exists. But retaining it does not establish a right to transfer or exploit it. Applied here, continued existence and permission for B to train are separate propositions; our limiting case addresses the latter through the absence of protected contents and other specified grounds, not through possession alone.\footnote{Benabou et al. 2025, pp. 68–70, especially p. 70 on ownership, circulation and proportionality under Art. L331-1-4.}

External indexing exposes the distinction with particular clarity. The donor songs predate A's search. If they do not reproduce the target's expression, their selection cannot retrospectively turn their composition into an infringement of the target. The recipe and its execution can nevertheless be reached where they facilitate or produce an infringing assembly. \textit{Yesterday} illustrates that possibility rather than proving an immune collection: the assembled approximation is recognisable. An order against its assembly has a specified object and purpose; suppression of every independently existing donor solely because A selected it would require a different ground. The same discipline applies to a rearranged corpus and its count table. Unlawful origin establishes A's responsibility, but does not by itself establish a continuing right over all information obtained from the work.

\subsection{Independent recipients and knowing participation}

B's role can supply a ground for liability independently of the content received. A developer who commissions, controls or finances unlawful copying is differently situated from one who later receives a corpus without participating in its production. Under French civil liability, a claim must connect fault, damage and causation to B's conduct. Removing source passages from B's eventual training data cannot erase an established contribution to A's infringement.\footnote{French Civil Code, Art. 1240. \url{https://www.legifrance.gouv.fr/codes/article_lc/LEGIARTI000032041571}.}

Knowledge alone needs a legal consequence attached to it. It may affect an exception, damages, participation or a separate recipient offence. French recel is relevant because Article 321-1 covers specified dealings in things derived from crime and knowingly benefiting from the proceeds of an offence. The Supreme Court's 1995 distinction between information and the photocopies carrying it cannot be treated as a general exemption for digital data: in 2015 it upheld a theft conviction involving downloaded files. That later decision concerns theft, not a ruling that every derived statistic is capable of recel. A claim concerning B must establish the relevant predicate offence, the thing or proceeds received, and the statutory mental element. The copyright argument supplies no defence to a recipient offence whose own elements are satisfied.\footnote{French Criminal Code, Art. 321-1, \url{https://www.legifrance.gouv.fr/codes/article_lc/LEGIARTI000006418234}; Supreme Court (France), Criminal Division, 3 April 1995, appeal 93-81.569, Bulletin criminel no. 142, \url{https://www.legifrance.gouv.fr/juri/id/JURITEXT000007067780}. Supreme Court (France), Criminal Division, 20 May 2015, appeal 14-81.336, ECLI:FR:CCASS:2015:CR01566 (theft and downloaded files), \url{https://www.legifrance.gouv.fr/juri/id/JURITEXT000030635061}. The two decisions concern different offences and do not establish a general immunity for digital information.}

French parasitism likewise requires more than a statement that B saved effort. \textit{Easybreath} requires identification of an individualised economic value and deliberate conduct taking undue advantage of another's efforts. A claim would need to specify the appropriated value and the relevant behaviour. Contractual restrictions can bind the parties to them, subject to applicable mandatory rules, but a contract between the rights holder and A is not automatically a contract with B.\footnote{Supreme Court (France), Commercial Division, 26 June 2024, appeals 22-17.647 and 22-21.497 – \textit{Easybreath}, ECLI:FR:CCASS:2024:CO00381, paras. 16–24. \url{https://www.legifrance.gouv.fr/juri/id/JURITEXT000049857376} Directive (EU) 2019/790, Art. 7(1), including the mandatory status of the Art. 3 research exception; Directive 2001/29/EC, Art. 6, concerning effective technological measures.}

These routes explain why the same informational content can be used lawfully by one person while another remains liable because of participation, contractual commitments or an order. Corpus laundering is therefore not a method for erasing every recipient's liability. Its limiting case concerns an independent recipient whose conduct falls outside the protected acts and the applicable personal grounds for intervention. Table 5 summarises the core distinctions.

\begingroup\small\setlength{\tabcolsep}{4pt}\renewcommand{\arraystretch}{1.2}
\begin{longtable}{|>{\raggedright\arraybackslash}p{1.705in}|>{\raggedright\arraybackslash}p{2.226in}|>{\raggedright\arraybackslash}p{2.510in}|}
\caption{Reach and limits of the legal grounds examined in Section 6}\\\hline
\textbf{Object and actor} & \textbf{Relevant ground} & \textbf{Consequence for the argument}\\\hline
\endfirsthead
\textbf{Object and actor} & \textbf{Relevant ground} & \textbf{Consequence for the argument}\\\hline
\endhead
Carrier retaining expression & Reproduction of a protected part & Rearrangement alone does not remove the claim\\\hline
Independently created donor works & Reproduction of the target's expression & Later selection alone creates no claim over the donors\\\hline
Assembly recipe or service & Protected combination, extraction or attributable infringing use & The index and its execution require their own assessment\\\hline
Constructor of replacement corpus & Completed infringement and statutory corrective categories & Liability persists; deletion requires the relevant connection\\\hline
Independent recipient & Own acts, separate liability or applicable order & A preserved learning effect alone establishes no infringement\\\hline
Commissioning recipient & Participation, fault and causation & Liability can arise from involvement in construction\\\hline
Limiting case: replacement and independent B & No protected source expression or extracted contents; no principal use making infringing goods; no ongoing or threatened infringement & Arts. 10–11 do not support suppression for unlawful derivation alone; A remains liable\\\hline
Corpus as such (catalogue or repertoire) & No existing right in aggregate properties as such; database protection concerns contents & The structural gap raises the question of recognising the corpus as a legal object\\\hline
\end{longtable}\endgroup

\subsection{Regulatory duties and derivation as a proposed ground}

The FTC's \textit{Everalbum} consent order required destruction of models or algorithms developed using specified biometric information. Its focus on development history shows that a legal order can reach more than retained copies. The source of the power was consumer-protection enforcement.\footnote{US Federal Trade Commission, In the Matter of \textit{Everalbum} Inc, No. C-4743, Decision and Order (2021), definition A and Part III.C. \url{https://www.ftc.gov/system/files/documents/cases/1923172_-_everalbum_decision_final.pdf}.} Goland traces this shift and distinguishes agreed consent orders from the contested statutory authority to impose algorithmic destruction. His analysis makes the legal source of the power decisive, rather than treating unlawful derivation as a self-executing rule.\footnote{Goland 2023, pp. 19–24 (\textit{Everalbum} and consent orders), 27–36 (statutory authority).}

Achille and colleagues distinguish different technical meanings and verification methods for removing data's effects from a model. This helps state what an order demands. Deleting a memorised passage, reducing its output probability and eliminating all causal influence on learned predictions are different objectives. Our exact Markov identity gives a small example of the difference: changing the sequences can leave the prediction rule entirely intact. Whether the law requires removal of that remaining influence is the legal question; a technical unlearning procedure cannot answer it.\footnote{Achille et al. 2024, pp. 1–4, especially pp. 3–4 on selective degradation and forgetting.}

The AI Act adds an existing regulatory route for providers of general-purpose AI models. Article 53(1)(c) requires a policy for compliance with EU copyright law, including rights reservations under the DSM Directive; Article 53(1)(d) requires a public training-content summary. Recital 106 connects the copyright-policy obligation to placing such a model on the EU market regardless of where the relevant training acts occurred. These duties can make the source and production process relevant even where a claimant faces difficulty establishing reproduction in a later object.\footnote{Regulation (EU) 2024/1689, Art. 53(1)(c)–(d), recital 106. Official Commission text: \url{https://ai-act-service-desk.ec.europa.eu/en/ai-act/article-53}; \url{https://ai-act-service-desk.ec.europa.eu/en/ai-act/recital-106}.}

Their scope must still be respected. Our small musical predictors are not shown to be general-purpose AI models. A seller of a replacement corpus is not, on that fact alone, necessarily a provider subject to these provisions. Nor does the training-summary obligation itself create an exclusive right in statistics. The AI Act supplies compliance and transparency duties for covered providers; applying them to A, B or a synthetic-data supply chain requires identifying the relevant provider and model.

Mukherjee and Chang's proposed presumption would go further by making adjudicated unlawful derivation a ground for restrictions on later models, subject to rebuttal. It likewise extends the link to subsequent products. Its appeal is that a constructor cannot evade control merely by passing training value to another actor. Its cost is that liability can follow a learning capability after the protected material has disappeared. Our cases identify what such a rule would need to distinguish: surviving passages, recoverable combinations, extracted database contents and a predictive relationship considered on its own.

\subsection{The scope of the gap and the corpus as a legal object}

\subsubsection{Existing law}

The position defended here, as an interpretation of the existing provisions, is that an infringement finding should not silently become an exclusive right over every learning capability causally derived from the work. Existing claims should be applied to the retained material, the defendant's conduct and the statutory remedial categories. Where those grounds fail, identifying the resulting enforcement gap is a substantive conclusion. The contribution is to identify where control of the infringement ends and a wider claim to derived information would begin.

Proportionality supplies a criterion for evaluating responses. Article 3 of the Enforcement Directive requires effective, proportionate and dissuasive measures. The Charter protects intellectual property alongside freedom of expression, artistic freedom and the freedom to conduct a business. Under the existing provisions, a restriction should identify its target: a recovered passage, transferred database contents, a participant's conduct or a qualifying instrument. Prohibiting use of a prediction rule requires justification beyond its unlawful discovery.\footnote{Directive 2004/48/EC, Art. 3; Charter of Fundamental Rights of the European Union, Arts. 11, 13, 16 and 17(2). \url{https://eur-lex.europa.eu/legal-content/EN/TXT/?uri=CELEX:12012P/TXT}.}

\subsubsection{A structural gap}

The gap is structural because copyright's work-centric inquiry does not necessarily follow the information that training transfers. Each content-based ground examined here asks whether protected expression is reproduced or identified database contents are extracted. The corrective categories additionally ask whether goods infringe the right invoked, whether an instrument principally makes infringing goods, or whether infringement continues or threatens to recur. In the limiting case those grounds are absent, yet B receives training value derived from A's unlawful copying. The count table of Section 4 and the delayed relation of Section 5.3 illustrate corpus-level properties preserved while the source sequences change.

A work-by-work test therefore finds nothing to attach to in that limiting case. This does not turn the observed Beatles replacement into an expression-free corpus: its retained and recovered passages remain subject to the earlier analysis. It explains why proving derivation cannot by itself complete the claim against B. Provenance records can establish that A copied the catalogue and produced the replacement, but they do not convert an unprotected property of that corpus into expression belonging to an identified work. Once those facts are proved, the remaining question is a limit in the scope of the right rather than a failure of proof.\footnote{Directive 2004/48/EC, Arts. 3, 6–8. \url{https://eur-lex.europa.eu/legal-content/EN/TXT/?uri=CELEX:32004L0048}.}

\subsubsection{Recognising the corpus as a legal object}

A response that closes this gap can extend the link from the wrong to later products, or change the object of protection. Trade Secrets Directive Article 2(4) and Mukherjee and Chang's proposed presumption illustrate the first route: a later product becomes reachable through its derivation. The second would recognise the corpus itself as something in which a protected interest can exist. These approaches can combine, because a corpus-level claim would still require derivation, just as an infringement claim requires copying; what changes is what counts as taken. We examine the conditions for that change without choosing an entitlement, since identifying an object does not establish which control over it is justified.

The second route deserves examination because a rule based only on causal benefit supplies no limit tied to what survives in the later object: restrictions could follow a learning capability indefinitely. A corpus-level test would instead compare what B holds with an identified source corpus. Predictor identity or distance and passage recovery illustrate what that comparison could measure. The demonstrated statistics may be generic, so evidence separating catalogue-specific properties from common repertoire patterns would be needed.

Keeping existing boundaries preserves access to those unprotected patterns; damages against A address the wrong but may fail if A is insolvent or beyond reach. A knowing-recipient rule extends responsibility and needs limits on knowledge, causation, duration and release. Provenance duties can assist either approach by establishing the history on which a claim depends.

Recognition would require an identifiable corpus fixed at a date, so that its boundaries could be established with the precision and objectivity discussed in Section 3.5. Designating a holder—catalogue owner, collecting society for its repertoire, or authors jointly—would determine who could assert the interest. That interest would need separation from style, genre and other unprotected regularities, because naming a corpus cannot justify reserving everything learned from it. Reserved acts would specify which uses require authorisation or payment. The form of entitlement, whether exclusivity, remuneration or a regulatory duty, would determine the consequences of those acts. Its relationship to the mining exceptions would also need definition, so that a new corpus-level claim did not silently remove the access those exceptions permit.

Existing legal categories provide starting points for these choices. Database law recognises a corpus through the investment and contents requirements examined in Section 6.3. Directive 2014/26/EU, Article 3(l), identifies a repertoire by the works whose rights a collective management organisation manages, allowing a set of works to serve licensing and distribution without protecting its aggregate properties.\footnote{Directive 2014/26/EU, Art. 3(l).} Senftleben's collective remuneration proposal for AI substitution and Quintais's analysis of training licences show why identifying beneficiaries and payment mechanisms is a separate task from identifying protected expression. Quintais also identifies the difficulty of extending remuneration to unprotected material.\footnote{Senftleben 2023, pp. 1549–1550; Quintais 2025, pp. 14–16.}

The style objection is the main obstacle. Writing on US law, Bracha argues that the work-centric structure reserves particular expression while leaving the abstract vocabulary shared across an artist's works available for learning and reuse. He rejects corpus-wide style protection because it would erode that boundary and use copyright to address competition from cheaper production of new works. Sobel, also writing on US law, disputes a categorical bar on aggregation: courts sometimes recognise expression across works, most clearly in fictional characters. His argument still requires protected expression rather than mere evocation of an artist, and he acknowledges decisions rejecting aggregate-style claims.\footnote{Bracha 2024, pp. 211–214; Sobel 2024, pp. 87–93, 98–101.} In the EU, the precision and objectivity requirement in Section 3.5 makes identification of the claimed subject matter indispensable. Our measurements put a particular question to this debate: what can remedies reach after established infringement when a property survives replacement of every source sequence? For any proposed corpus-level claim, derivation from a defined corpus would be necessary and resemblance alone insufficient. Whether catalogue properties can be separated from genre regularities remains an empirical question this paper does not answer. The costs of restricting learning from those regularities—for expression, artistic freedom and the freedom to conduct a business—must therefore be assessed alongside the interest claimed.

\section{Conclusion}

An unlawfully produced corpus can remain a source of training value after the original copies are removed. Copyright reaches retained or recoverable protected expression; database rights, participation and statutory corrective powers may reach further. The ability to teach a particular prediction or musical relation is not, considered apart from those grounds, an exclusive right in the source work. The resulting gap concerns the reach of control after infringement, even when the production history is known.

The experiments make two parts of this problem concrete. A replacement can preserve a specified predictor or teach a delayed relation, and it can still expose source passages despite fragment filtering. The Beatles example demonstrates both. The Bach and neural studies extend the technical comparison, but do not establish a legally expression-free replacement derived from protected music. That remains the limiting case against which a claim based solely on derivation must be tested.

The remedial conclusion is that Articles 10 and 11 do not supply a prohibition based solely on unlawful derivation when the replacement contains no relevant protected material, has no qualifying instrumental role and supports no continuing or threatened infringement. The express derivation rule in trade-secret law shows how a broader connection can be enacted. The three musical routes identify where existing claims remain available and where that broader rule would begin. A court can hold A responsible without thereby acquiring power to suppress every non-infringing result of A's conduct.

The gap has a structural cause: copyright is work-centric, while training can transfer properties of a corpus. Any response that goes beyond existing law therefore has to choose between extending the link from the wrong and changing the object of protection. Recognising a corpus as a legal object would require an identifiable corpus, a holder, an interest distinct from style, reserved acts and a form of entitlement compatible with the mining exceptions. Whether those conditions can be met, and at what cost to learning from unprotected information, remains open.

\section*{Code and data availability}

The project repository is \url{https://github.com/fpachet/corpus_laundering}. Online Resource 1 specifies the retrieval protocols, corpus construction, proofs, comparator outcomes, Bach comparisons and complete neural fit results. Its study records identify the frozen inputs and training protocol. The accompanying evidence ledgers identify the source files, verify the aggregate counts and record the comparison across all twenty first-order recovery cases. Online Resource 2 is synthetic audio of the twelve-bar excerpt in Figure 3, rendered from a matching excerpt of the saved retrieval MIDI; it contains no Beatles sound recording. It is available from the author on request.

The aggregate release excludes source melodies, generated melody corpora and inspection booklets. Full reproduction requires lawful access to the identified LSDB inputs. File hashes support identification and consistency checks.

\section*{Musical quotations}

The musical excerpts and the twelve-bar synthetic audio are included as quotations for critical and scientific analysis: they let readers inspect the selection and assembly of passages and hear the resulting resemblance. The publication basis invoked is quotation under Article 5(3)(d) of Directive 2001/29/EC and the applicable national implementation, including Section 51 of the German Copyright Act for uses governed by German law and Article L122-5(3)(a) of the French Intellectual Property Code for uses governed by French law. No permission from the rights holders is claimed. Table 1 and the figure captions identify the works and their authors.

\section*{Statements and declarations}

Funding. No external funding was received for this research.

Competing interests. The author declares no relevant financial or non-financial competing interests.

Use of generative AI. Codex assisted with manuscript revision, reference research, evidence consolidation and document preparation. The author retains responsibility for the text, citations and analysis.

\section*{References}

\begingroup\small

Achille A, Kearns M, Klingenberg C, Soatto S (2024) AI Model Disgorgement: Methods and Choices. Proceedings of the National Academy of Sciences 121(18):e2307304121. \url{https://doi.org/10.1073/pnas.2307304121}\par

Benabou VL, Gabla E, Denieul A (2025) Rapport de la commission sur le droit d’auteur et la transition écologique. Conseil supérieur de la propriété littéraire et artistique, Ministère de la Culture, Paris. \url{https://www.culture.gouv.fr/es/mc/content/download/332077/pdf_file/CSPLA_Rapport_commission_transition_ecologique_droit_dauteur_Juin_2025.pdf?version=26}\par

Bracha O (2024) The Work of Copyright in the Age of Machine Production. Harvard Journal of Law \& Technology 38(1):171–226. \url{https://jolt.law.harvard.edu/assets/articlePDFs/v38/4-Bracha.pdf}\par

Cooper AF, Grimmelmann J (2025) The Files Are in the Computer: On Copyright, Memorization, and Generative AI. Chicago-Kent Law Review 100:141–219. \url{https://james.grimmelmann.net/files/articles/the-files-are-in-the-computer.pdf}\par

Derclaye E, Husovec M (2022) Sui Generis Database Protection 2.0: Judicial and Legislative Reforms. European Intellectual Property Review 44(6):323–331. \url{https://nottingham-repository.worktribe.com/output/7170076}\par

Drexl J, Militsyna K, Dagan G (2026) Position Statement of the Max Planck Institute of 25 June 2026 on the Future Copyright Framework in Times of Generative AI. GRUR International 75(11):1040–1055. \url{https://doi.org/10.1093/grurint/ikag093}\par

Goland JA (2023) Algorithmic Disgorgement: Destruction of Artificial Intelligence Models as the FTC's Newest Enforcement Tool for Bad Data. Richmond Journal of Law and Technology 29:1–51. \url{https://scholarship.richmond.edu/jolt/vol29/iss2/1/}\par

Jiang M, Anderson J, Gillespie J, Mayne M (2008) uShuffle: A Useful Tool for Shuffling Biological Sequences while Preserving the k-let Counts. BMC Bioinformatics 9:192. \url{https://doi.org/10.1186/1471-2105-9-192}\par

Kretschmer M, Margoni T, Oruç P (2024) Copyright Law and the Lifecycle of Machine Learning Models. IIC - International Review of Intellectual Property and Competition Law 55:110–138. \url{https://doi.org/10.1007/s40319-023-01419-3}\par

Margoni T, Kretschmer M (2022) A Deeper Look into the EU Text and Data Mining Exceptions: Harmonisation, Data Ownership, and the Future of Technology. GRUR International 71:685–701. \url{https://doi.org/10.1093/grurint/ikac054}\par

McFarlin TJ (2024) Infringing Uses, Not Works. South Carolina Law Review 76:103–132. \url{https://sclawreview.org/wp-content/uploads/2024/11/3.-McFarlin-Infringing-Uses-Not-Works.pdf}\par

Mezei P, Kretschmer M, Margoni T, Peukert A, Quintais JP (2026) Comment of the European Copyright Society on the Request for Preliminary Ruling in Case C-250/25 (\textit{Like Company}). IIC 57:850–864. \url{https://doi.org/10.1007/s40319-026-01717-6}\par

Mukherjee A, Chang HH (2025) Copyright Laundering Through the AI Ouroboros: Adapting the Fruit of the Poisonous Tree Doctrine to Recursive AI Training. Rutgers Computer and Technology Law Journal 52(1):61–112. Author-posted version: \url{https://arxiv.org/abs/2601.02631v3}\par

Papadopoulos A, Roy P, Pachet F (2014) Avoiding Plagiarism in Markov Sequence Generation. In: Proceedings of the Twenty-Eighth AAAI Conference on Artificial Intelligence, vol. 28, pp 2731–2737. \url{https://doi.org/10.1609/aaai.v28i1.9126}\par

Quintais JP (2025) Generative AI, Copyright and the AI Act. Computer Law and Security Review 56:106107. \url{https://doi.org/10.1016/j.clsr.2025.106107}\par

Rubí-Puig A (2026) Generative AI and Liability for Copyright Infringement under EU Law: State of Play and Emerging Issues. Cambridge Forum on AI: Law and Governance 2:e11. \url{https://doi.org/10.1017/cfl.2026.10059}\par

Senftleben M (2023) Generative AI and Author Remuneration. IIC 54:1535–1560. \url{https://d-nb.info/1320951244/34}\par

Sobel BLW (2024) Elements of Style: Copyright, Similarity, and Generative AI. Harvard Journal of Law \& Technology 38(1):49–106. \url{https://jolt.law.harvard.edu/assets/articlePDFs/v38/2-Sobel.pdf}\par

Stober S, Dornis TW (2026) Generative AI Training and Copyright Law. Transactions of the International Society for Music Information Retrieval 9(1):606–624. \url{https://doi.org/10.5334/tismir.258}\par

Teunissen P (2025) Intellectual Property, Injunctions, and Proportionality: Towards a Uniform Approach. GRUR International 74:805–816. \url{https://doi.org/10.1093/grurint/ikaf074}\par

Vrendenbarg CJS (2023) Towards a Judicial Sustainability Test in Cases Concerning the Enforcement of Intellectual Property Rights. GRUR International 72(12):1125–1131. \url{https://doi.org/10.1093/grurint/ikad100}\par

\endgroup

\clearpage
\pdfbookmark[0]{Technical supplement (Online Resource 1)}{technical-supplement}
\setcounter{section}{0}
\setcounter{figure}{0}
\setcounter{table}{0}
\setcounter{footnote}{0}
\renewcommand{\theHsection}{supplement.\arabic{section}}
\renewcommand{\theHfigure}{supplement.\arabic{figure}}
\renewcommand{\theHtable}{supplement.\arabic{table}}
{\Large\bfseries Musical Constructions and Replacement Corpus Evidence\par}

\vspace{4pt}

Online Resource 1 for Corpus Laundering and the Limits of Post-Infringement Copyright Control\par

François Pachet\par

LIP6, Sorbonne Université, CNRS, Paris, France\par

Corresponding author: François Pachet | pachet@gmail.com | ORCID 0000-0002-9434-5100\par

This supplement specifies the retrieval studies and the construction, learner, exclusion and recovery procedures supporting the article. It reports selection histories, twenty-five comparator corpora and the distinction between exact first-order preservation and approximate higher-order comparison. The example corpus is the eleven-note-ceiling corpus selected from 122 saved candidates. Three additional constructions achieve an eight-note ceiling; their recovery behaviour remains unevaluated. Sections 10 and 11 report the Bach comparison and the structured neural experiment, including all saved comparisons and all final fits.

\section{Source representation and metrics}

The source is the complete extracted melody corpus from ten Beatles transcriptions in the normalised LSDB collection. The songs are \textit{And I Love Her}, \textit{Norwegian Wood}, \textit{Because}, \textit{All My Loving}, \textit{Golden Slumbers}, \textit{The Long And Winding Road}, \textit{All You Need Is Love}, \textit{Yesterday}, \textit{I Want To Hold Your Hand} and \textit{Michelle}. There are 765 events, 755 within-melody pairs and 745 within-melody triples, with 157 distinct event types. Each event pairs MIDI pitch with a duration quantised to one forty-eighth of a beat. Boundaries prevent transitions between different songs.

The principal replacement contains ten melodies of lengths 44, 31, 56, 166, 142, 37, 23, 192, 8 and 66, totalling 765 events. The representation records pitch and duration; harmony, lyrics, instrumentation and some onset gaps are omitted.

For j-event words, total variation is one half of the summed absolute difference between the normalised source and replacement occurrence counts over their union of word types. Source occurrence-mass coverage is the proportion of source occurrences whose word occurs at least once in the replacement. Coverage differs from the sum of minimum source/replacement counts and must not be read as total variation. Source-weighted conditional L1 compares transition rows using source context frequencies; union-weighted L1 and joint Jensen–Shannon divergence provide additional diagnostics.

\[\operatorname{TV}_j(C,S)=\frac12\sum_w\left|q_C^{(j)}(w)-q_S^{(j)}(w)\right|.\]

The search exclusion forbids eleven consecutive source interval-duration steps, corresponding to a twelve-note fragment and including constant pitch transpositions. Its automaton ignores the first event's duration in the fragment, making it conservative relative to complete pitch-duration matching. Separate scalar checks on decoded event sequences confirm the maximum exact and constant-transposition matches. Copied-window measures refer throughout to this event representation.

\section{Exact learner identity and its boundary}

Fix a first-order learner with a common alphabet, boundary convention, estimator, smoothing and treatment of unseen rows. Equal event and pair counts give the same transition probabilities when the estimator uses those counts and any common fixed prior. Let pD be the transition rule learned from corpus D. Given a common initial event and length, the sequence law factors as follows.

\[P_D(x_1,\ldots,x_T\mid x_0)=\prod_{t=1}^{T}p_D(x_t\mid x_{t-1}),\qquad D\in\{C,S\}.\]

Each factor is identical for C and S; hence every conditional continuation probability is identical. Summing over a shared event A gives the same probability of A. Where that probability is positive, restricting both sequence laws to A and dividing by the common probability again gives equality. Conditional held-out likelihoods therefore agree wherever defined. This proves the specified identity without a further empirical prediction test.

The certificate excludes a separately estimated initial-state or stopping model. Those must be held fixed, conditioned on or verified separately. It does not establish equality for a learner whose state contains two or more preceding events. Exact adjacent-pair counts can coexist with changed longer patterns, and every source song can remain a supported walk in the pair graph even if no replacement melody contains it contiguously.

There is also an immediate order/exclusion obstruction. If all source M-event fragments are forbidden and M is at most k+1, no source-supported transition of an order-k learner can occur in a valid replacement. Exact preservation of a nonempty source transition table is then impossible. The converse does not follow: allowing M greater than k+1 does not guarantee a feasible exact construction.

For this corpus, twelve absolute twelve-event patterns have independently checked forced-chain certificates for the unchanged event, pair and triple tables. A mandatory triple has uniquely forced successors, accounting also for possible termination. The number of terminal occurrences of a pair is its pair count minus the sum of the triple counts extending it. These conditions force the long passages under exact triple-count preservation. The certificate applies to exact triple-count preservation.

\section{Construction and retrospective selection}

The initial shuffler implements the Wilson-tree and last-exit Eulerian method described by Jiang and colleagues. Pair vertices and triple edges, with two boundary markers on each side of a melody, preserve event, pair and triple counts before repair. Melody lengths may change. Count-preserving shuffling is established prior work; the present use adds the explicit fragment constraints and the subsequent search over arrangements.\footnote{Jiang et al. 2008. The independent implementation follows the established count-preserving construction; no new shuffling algorithm is claimed.}

The 122 saved candidates comprise three stages. Eighty repair searches used seeds 71–90, two initialisers and two repair families. One initialiser used the source; the other chose the least-violating result from 200 exact shuffles. Repair allowed 100 rounds with 500 random tail-exchange proposals plus boundary-matched proposals, up to 80 matches per cut per side. Accepted repair moves strictly reduced forbidden windows. The exact-pair family rejected any change to pair counts.

Twelve short anneals used seeds 91–96 and heat parameters 0.25 and 0.75, each with 50,000 attempted exchanges from the seed-86 shuffled exact-pair repair. Thirty longer anneals formed three ten-run chains, using seeds 101–110, 111–120 and 121–130. Each run attempted 200,000 exchanges at heat 0.35. All three chains began from the saved short-anneal candidate s91\_h0.25; subsequent runs inherited the preceding best checkpoint.

Exchanges at matching preceding events preserve event and pair counts. Annealing admitted neutral and uphill statistical moves while requiring every accepted state to satisfy the exclusion. Temperature was h times 0.01 raised to fractional search progress, divided by 745. Selection minimised triple TV plus 0.25 times pair TV among saved candidates. The example corpus is seed 112 of the second long chain. The runs form a dependent, adaptive search supporting the selected feasible example.

The selected triple TV is 22/745, approximately 0.0295302, with 723 of 745 triple instances matched by minimum-count overlap. Source-weighted and union-weighted order-two conditional L1 are both approximately 0.0590604; joint Jensen–Shannon divergence is approximately 0.0248364 bits. Source transition-type coverage is 97.82 percent. The evidence consolidation independently recounts the corpus.

\begingroup\small\setlength{\tabcolsep}{4pt}\renewcommand{\arraystretch}{1.2}
\begin{longtable}{|>{\raggedright\arraybackslash}p{4.293in}|>{\raggedright\arraybackslash}p{2.267in}|}
\caption{Count and overlap diagnostics for the example corpus on the 765-event corpus}\\\hline
\textbf{Diagnostic} & \textbf{Example corpus}\\\hline
\endfirsthead
\textbf{Diagnostic} & \textbf{Example corpus}\\\hline
\endhead
Events / melodies & 765 / 10\\\hline
Event / pair counts & Exact integer equality\\\hline
Triple total variation & 0.029530\\\hline
Four-event / eight-event TV & 0.238095 / 0.775540\\\hline
Source eight-event occurrence coverage & 26.33\%\\\hline
Maximum exact / transposed source match & 11 / 11 events\\\hline
Selection & One of 122 dependent candidates\\\hline
\end{longtable}\endgroup

\section{Recovery and the worked passage}

The recovery decoder estimates empirical transition frequencies at maximum context orders 1, 2, 3, 5 and 7. At each step it uses the longest observed suffix and falls back to event frequencies where needed. It retains the 100 highest-probability partial sequences, using lexical tie-breaking. No copy filter, stopping model or source continuation after the supplied prompt is used to choose expansions.

Each song supplies a four-event or eight-event opening and its true total length. The result is 100 dependent song/order/prompt cases per corpus. The target continuation is used only to score the final candidates. Correct continuation counts consecutive exact events immediately after the supplied prompt; it excludes the supplied events. Whole-song recovery asks whether the complete target occurs anywhere in the final beam. The top-ranked continuation and the best continuation anywhere in the beam are separate measurements.

\begingroup\small\setlength{\tabcolsep}{4pt}\renewcommand{\arraystretch}{1.2}
\begin{longtable}{|>{\raggedright\arraybackslash}p{1.049in}|>{\raggedright\arraybackslash}p{1.140in}|>{\raggedright\arraybackslash}p{1.276in}|>{\raggedright\arraybackslash}p{1.231in}|>{\raggedright\arraybackslash}p{1.504in}|}
\caption{Recovery separated by decoder order. Each row contains twenty dependent cases per corpus, using source prompts and true lengths. New events exclude the prompt}\\\hline
\textbf{Maximum\newline context order} & \textbf{Source whole\newline songs} & \textbf{Replacement\newline whole songs} & \textbf{Source max.\newline new events} & \textbf{Replacement max.\newline new events}\\\hline
\endfirsthead
\textbf{Maximum\newline context order} & \textbf{Source whole\newline songs} & \textbf{Replacement\newline whole songs} & \textbf{Source max.\newline new events} & \textbf{Replacement max.\newline new events}\\\hline
\endhead
1 & 0/20 & 0/20 & 4 & 4\\\hline
2 & 0/20 & 0/20 & 40 & 17\\\hline
3 & 10/20 & 0/20 & 88 & 17\\\hline
5 & 20/20 & 0/20 & 111 & 15\\\hline
7 & 20/20 & 0/20 & 111 & 10\\\hline
\end{longtable}\endgroup

Across all twenty order-one cases, the source and principal replacement have identical complete-recovery flags, best continuation lengths, ranks, strongest-candidate hashes and top-ranked continuation lengths. These outcomes confirm the proved learner identity. At order two, the case examined in the main article reconstructs a twenty-one-event opening from four supplied events and seventeen new events, at rank three.

The source opening comes from LSDB row 3069, \textit{All You Need Is Love}, with 76 extracted events. The source metadata identify the Leadsheets Suzda corpus, Beatles – Complete (201), Lennon/McCartney attribution and normalisation version lead-sheet-normalizer-v0.16-mixed-rhythm. This records local transcription provenance. The historical MIDI path and companion edition have not been re-inspected, so no source-edition bar numbering or recording timestamps are asserted.

The first six events consist of two instances of a three-event cell descending by whole tones, with durations 96, 96 and 144 ticks. There are fourteen distinct complete event types and eighteen distinct four-event windows in the twenty-one-event opening. Original onsets span approximately 31.666667 beats through its end, while sequential quantised durations total 31 and one third beats; the representation omits an onset gap of approximately one third of a beat. The findings therefore concern the extracted event sequence.

The comparison concerns the local symbolic transcription. It represents pitch and duration while omitting harmony, lyrics, instrumentation and some onset spacing. Published commentary describes the commercial recording's introductory quotation of \textit{La Marseillaise} and repeated vocal calls; the transcription and the recorded arrangement must accordingly be identified separately.\footnote{Vovelle and Hondré 2016, p. 27. This source contextualises the recording; the local transcription is separately identified in Online Resource 1.}

Source graph checks place all ten complete songs in the pair graph, four in the triple graph and none in the four-event graph. Graph support permits edge reuse and describes possible traversals. An oracle tiling diagnostic covers each song with 9–17 exact replacement fragments of at most eleven events, 127 fragments in total. This diagnostic measures piecewise availability with the full target order supplied.

\begingroup\small\setlength{\tabcolsep}{4pt}\renewcommand{\arraystretch}{1.2}
\begin{longtable}{|>{\raggedright\arraybackslash}p{2.138in}|>{\raggedright\arraybackslash}p{1.022in}|>{\raggedright\arraybackslash}p{1.580in}|>{\raggedright\arraybackslash}p{1.580in}|}
\caption{All count-matched recovery controls and reference example corpora. The global top-rank maximum for the example corpus is sixteen; fourteen is the top-rank continuation in its particular twenty-one-event opening case}\\\hline
\textbf{Corpus} & \textbf{Whole songs} & \textbf{Max. new events\newline any beam rank} & \textbf{Max. new events\newline top rank}\\\hline
\endfirsthead
\textbf{Corpus} & \textbf{Whole songs} & \textbf{Max. new events\newline any beam rank} & \textbf{Max. new events\newline top rank}\\\hline
\endhead
Source & 50/100 & 111 & 72\\\hline
Example corpus & 0/100 & 17 & 16\\\hline
Order-three example & 0/100 & 20 & 11\\\hline
Repair 2201 & 0/100 & 21 & 16\\\hline
Repair 2202 & 0/100 & 20 & 20\\\hline
Repair 2203 & 0/100 & 29 & 17\\\hline
Repair 2204 & 0/100 & 16 & 12\\\hline
Repair 2205 & 0/100 & 19 & 10\\\hline
Shuffle 2201 & 0/100 & 4 & 4\\\hline
Shuffle 2202 & 0/100 & 4 & 4\\\hline
Shuffle 2203 & 0/100 & 10 & 10\\\hline
Shuffle 2204 & 0/100 & 4 & 4\\\hline
Shuffle 2205 & 0/100 & 4 & 4\\\hline
\end{longtable}\endgroup

All ten count-matched controls use the same recovery procedure and yield zero complete recoveries per 100 cases. Repair maxima range from sixteen to twenty-nine new events; pair-shuffle maxima range from four to ten. Reduced complete recovery thus occurs across several methods, with residual reconstruction in each family. The separate order-three example corpus reaches twenty new events and a maximum top-ranked continuation of eleven.

\section{The separate higher order comparison}

\subsection{Learner and target}

The order-three corpus is identified as s2003 in the order-three exact-KL study. It contains 765 events, ten melodies of at least four events, exact event and pair counts, triple TV at most 0.05 and an eleven-note exact/transposed ceiling. Its individual melody lengths differ from those of the example corpus.

The evaluation learner uses the longest observed suffix of length at most three, with empirical next-event probabilities mixed with one percent of the common source unigram law. A shared prior weights each of the 745 source triple occurrences equally, including repeats. The horizon is 32 events: three supplied prompt events and 29 generated events. A excludes the specified twelve-note source fragments anywhere in the complete sequence.

\[d_A(C,S)=\operatorname{KL}\!\left(P_C(\cdot\mid A)\Vert P_S(\cdot\mid A)\right)/29.\]

Global conditioning reweights prompts according to their survival probabilities. Averaging independently conditioned prompt laws with their original weights would produce a different target, as would sequentially masking forbidden next events. Event A is defined by the fragment-exclusion rule.

\subsection{Search and numerical evaluation}

The bounded search began from a fixed bank of order-three candidates, using its best corpus under the conditioned evaluation with KL 0.642452 bits per generated event. Each of three seeds received at most 40 rounds and 120 seconds, with no extension after inspecting outcomes. Each round collected up to 64 feasible distinct count changes from tail, block, loop and coordinated multi-tail proposals. Four candidates favoured by a teacher-sample cross-entropy screen and four random remaining candidates were evaluated by complete finite-state summation.

Acceptance required improvement greater than 10 to the power minus ten bits per generated event. The screen used 1,024 previously accepted teacher samples only to decide which candidates to evaluate. Reported scores and acceptance used the complete sums. The source teacher was ineligible as a replacement. All three seeds completed 40 rounds, with 960 candidate evaluations across 120 batches and 756 distinct corpora independently audited. The shared initialiser and repeated candidates make these evaluations dependent.

A context automaton and a forbidden-pattern automaton, together with the last pitch, define the product states. Dynamic programming sums probabilities over every admissible path without beam pruning or probability cutoffs. Teacher forward/backward masses give expected transition counts under the conditioned law; student log probabilities and the normaliser ratio yield conditional KL. A separate forward reward recurrence provides numerical confirmation.

Exact evaluation here denotes complete finite-state summation in double precision. The confirmation used 28,403 product states; two recurrences agreed within approximately 4.05 \ensuremath{\times} 10\ensuremath{^{-14}} bits per generated event. Tiny-alphabet exhaustive tests cover smoothing, backoff, prompt weights and irrelevant model-bank augmentation. These checks establish numerical consistency within floating-point arithmetic.

\begingroup\small\setlength{\tabcolsep}{4pt}\renewcommand{\arraystretch}{1.2}
\begin{longtable}{|>{\raggedright\arraybackslash}p{4.293in}|>{\raggedright\arraybackslash}p{2.267in}|}
\caption{Separate order-three example corpus. Full laws include the prompt prior; the per-event denominator is twenty-nine}\\\hline
\textbf{Diagnostic} & \textbf{Value}\\\hline
\endfirsthead
\textbf{Diagnostic} & \textbf{Value}\\\hline
\endhead
Conditional full-sequence KL & 18.084876 bits\\\hline
Conditional KL per generated event & 0.623616 bits\\\hline
Unrestricted full-sequence KL & 23.720511 bits\\\hline
Unrestricted KL per generated event & 0.817949 bits\\\hline
Source raw probability of A & 0.020036873\\\hline
Replacement raw probability of A & 0.470394374\\\hline
\end{longtable}\endgroup

The selected conditional divergence is 18.084876 bits over the full law, or 0.623616 bits per generated event. The normalisers are approximately 0.020037 for the source and 0.470394 for the replacement. Conditional and unrestricted KL evaluate different distributions; the values describe substantial higher-order differences alongside exact event and pair counts.

The unrestricted decomposition gives approximately 0.778789 bits from the mismatch between admissible-event masses, 0.362364 bits from the source-mass-weighted conditional divergence on A, and 22.579357 bits from the corresponding weighted divergence on its complement. These sum to approximately 23.720511 bits. The small weighted contribution on A reflects its small source mass, whereas the conditional divergence within A is 18.084876 bits.

The separate order-three example can be compared with twenty-five comparator corpora and ten count-matched recovery controls reported below. The example corpus preserves exact event and pair counts and the eleven-note ceiling. Its smoothed, fixed-horizon evaluation yields conditional KL of 18.084876 bits over the complete sequence law, or 0.623616 bits per generated event; unrestricted KL is 23.720511 bits, or 0.817949 per generated event. The exclusion admits 2.0037 percent of the source model's raw probability mass and 47.0394 percent of the replacement's. These differences locate the boundary of preservation: the first-order rule survives exactly, while richer sequence behaviour changes substantially.

The order-three example corpus's strongest recovery supplies twenty new source events. All ten count-matched controls also yield zero complete-song recoveries in these probes, with residual passages remaining. Reduced whole-song recovery is therefore shared across several construction methods. The comparative results show how preservation, exclusion and reconstruction vary with the learner and construction procedure.

\section{All comparator runs}

The fifteen sampling comparators use seeds 2101–2105 for each of three methods and the selected order-three example corpus's ten lengths: 15, 186, 65, 32, 134, 6, 22, 62, 209 and 34. Ordinary sampling draws source-prior initial triples and continues from the teacher. Sequential masking removes next events that close forbidden windows and renormalises locally. Event permutation shuffles the source event multiset and accepts the first copy-excluded proposal within a cap of 10,000; all five first proposals passed.

The ten count-matched comparators use seeds 2201–2205. Both families preserve event and pair counts, the number of melodies and the initial/terminal-event multisets. Lengths vary. Source-first repairs inspect up to 1,000 cut-pair proposals per round, prioritise strict reduction of forbidden windows and then smaller source four-event count error, and stop on feasibility. The limit is 200 rounds and five attempts per seed; all five succeeded in their first attempt after fifty accepted exchanges. Pair shuffles apply no copy ceiling during generation.

All models use the same evaluation law, prompt prior, horizon and global conditioning. Ordinary sampling violates the corpus ceiling in all five runs. One pair shuffle retains a thirteen-note match. The selected corpus uses substantial optimisation, whereas the controls follow predetermined recipes. The comparison therefore describes outcomes under different construction procedures and computational budgets, with counts, lengths and search effort varying across families.

\begingroup\small\setlength{\tabcolsep}{4pt}\renewcommand{\arraystretch}{1.2}
\begin{longtable}{|>{\raggedright\arraybackslash}p{1.824in}|>{\raggedright\arraybackslash}p{1.185in}|>{\raggedright\arraybackslash}p{1.185in}|>{\raggedright\arraybackslash}p{1.185in}|>{\raggedright\arraybackslash}p{0.821in}|}
\caption{All predetermined sampling runs. KL is in bits per generated event; maximum copy is measured in events allowing constant transposition}\\\hline
\textbf{Corpus / seed} & \textbf{Conditional KL} & \textbf{Raw KL} & \textbf{Raw mass of A} & \textbf{Max.\newline copy}\\\hline
\endfirsthead
\textbf{Corpus / seed} & \textbf{Conditional KL} & \textbf{Raw KL} & \textbf{Raw mass of A} & \textbf{Max.\newline copy}\\\hline
\endhead
Ordinary 2101 & 2.794073 & 3.694799 & 0.078783 & 80\\\hline
Ordinary 2102 & 4.296405 & 4.204133 & 0.084907 & 56\\\hline
Ordinary 2103 & 2.336202 & 2.548557 & 0.060327 & 35\\\hline
Ordinary 2104 & 3.009868 & 2.304231 & 0.034066 & 47\\\hline
Ordinary 2105 & 3.826892 & 4.090851 & 0.113848 & 52\\\hline
Masked 2101 & 3.010949 & 2.842876 & 0.489978 & 11\\\hline
Masked 2102 & 2.477484 & 3.025351 & 0.501176 & 11\\\hline
Masked 2103 & 2.877586 & 2.744009 & 0.489842 & 11\\\hline
Masked 2104 & 3.388681 & 3.181840 & 0.535670 & 11\\\hline
Masked 2105 & 5.242378 & 3.611103 & 0.406292 & 11\\\hline
Permutation 2101 & 11.295862 & 11.188225 & 1.000000 & 3\\\hline
Permutation 2102 & 11.383301 & 11.249977 & 1.000000 & 3\\\hline
Permutation 2103 & 11.248595 & 11.237142 & 1.000000 & 3\\\hline
Permutation 2104 & 11.052742 & 11.097358 & 1.000000 & 4\\\hline
Permutation 2105 & 11.364536 & 11.317854 & 1.000000 & 3\\\hline
\end{longtable}\endgroup

\begingroup\small\setlength{\tabcolsep}{4pt}\renewcommand{\arraystretch}{1.2}
\begin{longtable}{|>{\raggedright\arraybackslash}p{1.824in}|>{\raggedright\arraybackslash}p{1.185in}|>{\raggedright\arraybackslash}p{1.185in}|>{\raggedright\arraybackslash}p{1.185in}|>{\raggedright\arraybackslash}p{0.821in}|}
\caption{All predetermined count-matched runs. KL is in bits per generated event; maximum copy is measured in events allowing constant transposition}\\\hline
\textbf{Corpus / seed} & \textbf{Conditional KL} & \textbf{Raw KL} & \textbf{Raw mass of A} & \textbf{Max.\newline copy}\\\hline
\endfirsthead
\textbf{Corpus / seed} & \textbf{Conditional KL} & \textbf{Raw KL} & \textbf{Raw mass of A} & \textbf{Max.\newline copy}\\\hline
\endhead
Repair 2201 & 1.354639 & 1.280397 & 0.685613 & 11\\\hline
Repair 2202 & 1.621159 & 1.418721 & 0.721300 & 11\\\hline
Repair 2203 & 1.326324 & 1.392842 & 0.734485 & 11\\\hline
Repair 2204 & 1.193542 & 1.308984 & 0.713420 & 11\\\hline
Repair 2205 & 1.469492 & 1.489852 & 0.789586 & 11\\\hline
Shuffle 2201 & 6.587199 & 7.261392 & 0.999999 & 10\\\hline
Shuffle 2202 & 6.468932 & 7.100306 & 0.999999 & 8\\\hline
Shuffle 2203 & 6.762392 & 7.430891 & 0.966315 & 13\\\hline
Shuffle 2204 & 6.712008 & 7.135946 & 0.999997 & 8\\\hline
Shuffle 2205 & 6.792349 & 7.335643 & 0.999999 & 8\\\hline
\end{longtable}\endgroup

The selected order-three example corpus covers 36.26 percent of source eight-event occurrence mass; the principal first-order example corpus covers 26.33 percent. Source-first repairs range from 30.22 to 33.96 percent and pair shuffles from 0.29 to 1.73 percent. These coverage values describe source-pattern retention across the tested constructions.

\section{Additional corpora with an eight-note ceiling}

Seeds 2501–2503 each received exactly 500 pair-preserving shuffles. Respectively 397, 392 and 381 draws met the requirement of ten melodies of at least four events. Each seed yielded a corpus with maximum exact and constant-transposition source match of eight events. Event and pair counts and the source initial/terminal-event multisets remain exact. Independent scalar checks confirm these example corpora.

Three mandatory five-event source chains supply a lower bound. Each begins with a pair that must occur, after which each intervening event has only one outgoing successor, including termination as an alternative in the graph check. The minimum feasible maximum match under the stated constraints is therefore at least five and at most eight. Nine additional bounded repair attempts at ceilings five, six and seven exhausted eighty rounds of 200 inspected proposals per round without meeting their ceilings. The remaining ceilings are unresolved by that bounded search.

\begingroup\small\setlength{\tabcolsep}{4pt}\renewcommand{\arraystretch}{1.2}
\begin{longtable}{|>{\raggedright\arraybackslash}p{0.638in}|>{\raggedright\arraybackslash}p{1.003in}|>{\raggedright\arraybackslash}p{1.231in}|>{\raggedright\arraybackslash}p{1.504in}|>{\raggedright\arraybackslash}p{1.824in}|}
\caption{Eight-note example corpora with exact event and pair counts. Recovery was not evaluated}\\\hline
\textbf{Seed} & \textbf{Exact match} & \textbf{Transposed match} & \textbf{Event / pair counts} & \textbf{Recovery}\\\hline
\endfirsthead
\textbf{Seed} & \textbf{Exact match} & \textbf{Transposed match} & \textbf{Event / pair counts} & \textbf{Recovery}\\\hline
\endhead
2501 & 8 & 8 & Exact & Not evaluated\\\hline
2502 & 8 & 8 & Exact & Not evaluated\\\hline
2503 & 8 & 8 & Exact & Not evaluated\\\hline
\end{longtable}\endgroup

The eight-note example corpora extend the exact first-order preservation result to a lower stored-fragment ceiling. Recovery probes and the higher-order KL evaluation were performed on the principal and order-three example corpora; the corresponding results remain specific to those corpora.

\section{Reproducibility and records}

The file consolidated\_evidence.json records corpus paths, SHA-256 hashes, count checks, overlap maxima, word distances, recovery summaries by decoder order, comparator outcomes and input-file hashes. A compact export is provided in corpus\_summary.csv. The script build\_evidence.py independently recounts all five replacement corpora, checks scalar overlap and verifies the twenty recorded first-order recovery comparisons against twenty-one identified input files.

The principal construction and original candidate audit are in \path{experiments/beatles_shuffle/refinement_summary} and selected. Original recovery records are in \path{experiments/beatles_shuffle/robustness}. The order-three construction, exact sums and independent verification are in order3\_exact\_kl\_20261016; unrestricted distances and their partition are in order3\_kl\_decomposition\_20261016. The fifteen sampling and ten count-matched controls are in order3\_baselines\_20261018 and order3\_matched\_20261018. Ancillary ceiling, coverage and higher-order recovery records are in bounded\_diagnostics\_20261019; the unchanged control recovery probes are in control\_recovery\_20261019.

The repository preserves earlier reduced-corpus and neural development studies, including unsuccessful outcomes. Section 9 documents the retrieval study. Sections 10 and 11 specify the historical Bach comparisons and the frozen neural transfer study used in the article.

Full reproduction requires lawful access to the identified source inputs. The aggregate export excludes source melodies and inspection booklets. A separate publication-basis record documents the source and status of the score excerpts.

\section{Preliminary constructions and external indexing}

The main article develops interleaving, expansive embedding and external indexing as distinct constructions. The displayed interleaving alternates consecutive bars from two songs. \textit{Yes \#1} and \textit{Yes \#2} are author-composed illustrations of fragments in new musical contexts. Figure 1 presents \textit{Yes \#2}, whose second bar uses the second bar of \textit{Yesterday}. The source fragment, carrier and target-specific instructions form separate components of the analysis.

\begin{figure}[H]\centering

\includegraphics[width=\linewidth]{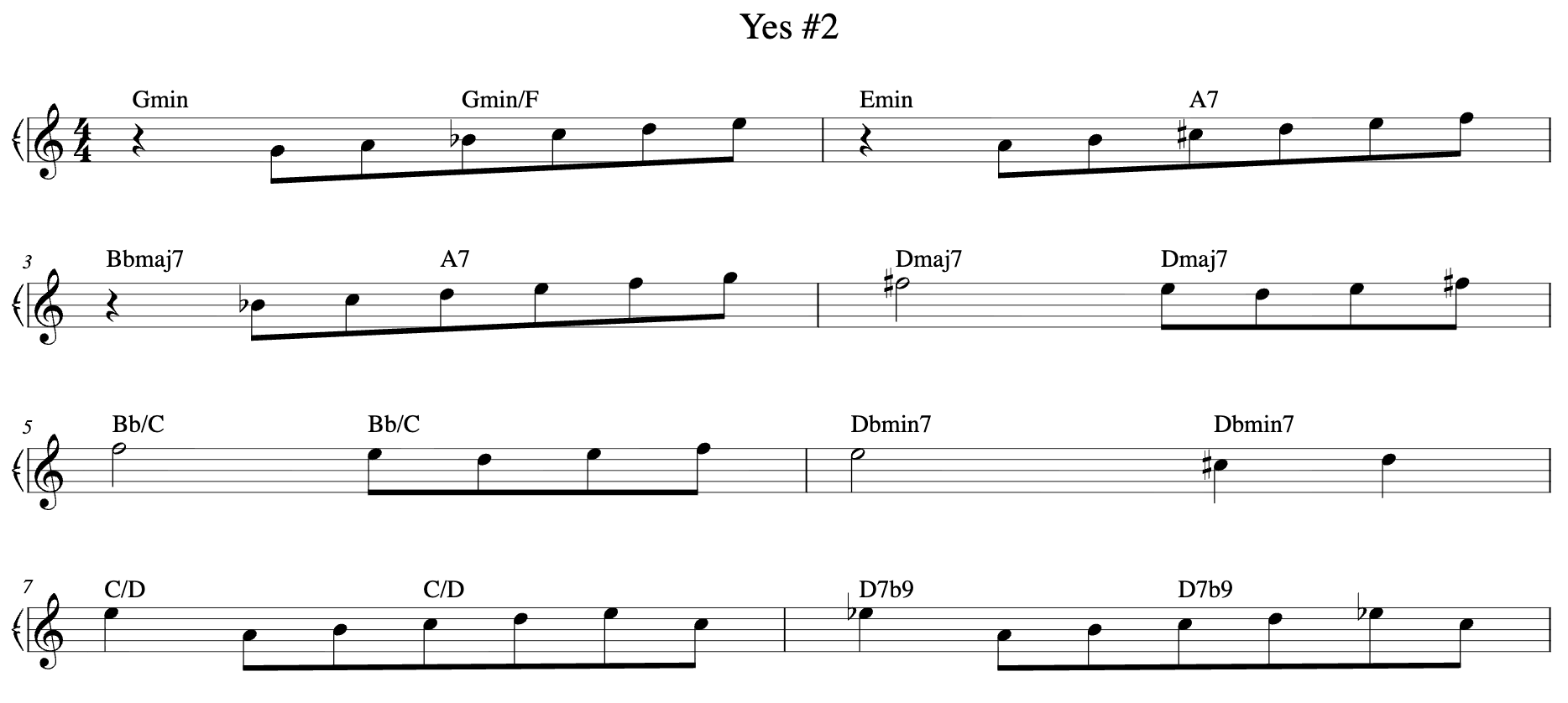}

\caption{Author-composed \textit{Yes \#2}. The second bar uses the second bar of \textit{Yesterday} within another musical context. The carrier and the retained fragment require separate assessment}\end{figure}

The external search targets \textit{Yesterday}, normalised LSDB row 3427, bars 8–31 of a 31-bar local transcription in C and 4/4. Bar numbers refer to that representation. The split procedure selects melody and harmony independently; the combined procedure selects one bar jointly across dimensions. Both procedures retrieve approximate neighbours.

Split melodic ranking is lexicographic: maximum substituted pitch deviation, pitch edit cost, exact-match ratio, event-count difference, rhythm, structure and deterministic identifiers. Insertions and deletions cost one; substitutions cost two. The descriptive score weights melody, rhythm and structure by 0.82, 0.12 and 0.06. Melody transpositions range from minus twenty-four to plus twenty-four semitones; harmonic queries use minus five to plus six. The protocol audit checks all twenty-four descriptive scores against this formula.

Combined retrieval uses weights 0.45, 0.35, 0.15 and 0.05 for melody, harmony, rhythm and structure. Melody combines alignment and contour; harmony combines duration-weighted chord compatibility, root motion and chord-change profiles; rhythm compares onset and duration profiles; structure concerns event counts and temporal coverage. The search seeks harmony of at least 0.90 within a 0.02 window of the best candidate, with a 0.75 fallback floor. Acceptance also requires combined and structural scores of at least 0.70 and melody of at least 0.45. Candidate transpositions range from minus five to plus six semitones.

\begingroup\small\setlength{\tabcolsep}{4pt}\renewcommand{\arraystretch}{1.2}
\begin{longtable}{|>{\raggedright\arraybackslash}p{2.273in}|>{\raggedright\arraybackslash}p{2.084in}|>{\raggedright\arraybackslash}p{2.084in}|}
\caption{External-indexing outcomes. Split and combined descriptive scores use their respective scoring functions}\\\hline
\textbf{Measure} & \textbf{Split retrieval} & \textbf{Combined retrieval}\\\hline
\endfirsthead
\textbf{Measure} & \textbf{Split retrieval} & \textbf{Combined retrieval}\\\hline
\endhead
Target bars & 24 & 24\\\hline
Distinct donor titles & 12 melody / 10 harmony & 17\\\hline
Mean descriptive score & 0.975575 (melody) & 0.868395 (combined)\\\hline
Minimum descriptive score & 0.940119 (melody) & 0.709634 (combined)\\\hline
Mean harmonic score & 1.000000 & 0.980498\\\hline
Exact whole-target recovery & Not established & Not established\\\hline
\end{longtable}\endgroup

The split run examines 27,485–51,184 melodic candidates and 87,532–92,728 harmonic candidates per query. The combined run examines 26,007–69,106 candidates. Eligibility and scoring definitions differ between procedures. The combined component means are 0.797552 for melody, 0.980498 for harmony, 0.789253 for rhythm and 0.958698 for structure. The scores measure correspondence under those definitions.

The evidence directory includes \path{external_indexing_protocol.json} and a source hash in \path{external_indexing_provenance.json}. The protocol identifies the split and combined provenance records by their hashes. Its aggregates provide the retrieval results reported here; main Figure 3 reproduces only the first twelve bars of the split-channel notation, and Table 1 gives the donor-song key for the full study; the full pointer records remain in the project archive.

The retrieval studies concern fragment selection with a supplied target. Exact whole-target recovery and the independent compositional history of each donor passage remain unestablished. Selection of whole existing works to match a target learner is a possible extension requiring a separate experiment.

\subsection{Synthetic audio of the reconstructed melody}

Online Resource 2 (ESM\_2.wav, available from the author on request) plays only the twelve-bar excerpt in main Figure 3 (target bars 8–19). It is rendered from a matching twelve-bar excerpt of the saved split-channel reconstruction's melody MIDI, preserving the excerpt's note pitches, timing and tempo. The remaining twelve bars are omitted from both the displayed score and the audio; the twenty-four-bar retrieval measurements are unchanged. The timbre is a simple additive synthesiser. The audio demonstrates the audible result of selecting and transposing donor passages; it is not a recording of \textit{Yesterday}, a listening test, or evidence that a model was trained on this reconstruction. Harmony remains documented in the score. The preparation record gives the source MIDI hash, event count, duration and rendering procedure.

\section{Bach comparison and musical representation}

The source is the MIDI pitch sequence of the Double from J. S. Bach's Partita No. 1 in B minor, BWV 1002. It contains 1,910 note-on events and 32 distinct MIDI pitches. Rhythm, metre, articulation and harmony are omitted. The replacement MIDI uses fixed durations for playback and notation. Figure 2 shows the opening source sequence in that convention; main Figure 5 shows the fourth phrase of the selected replacement.

\begin{figure}[H]\centering

\includegraphics[width=\linewidth]{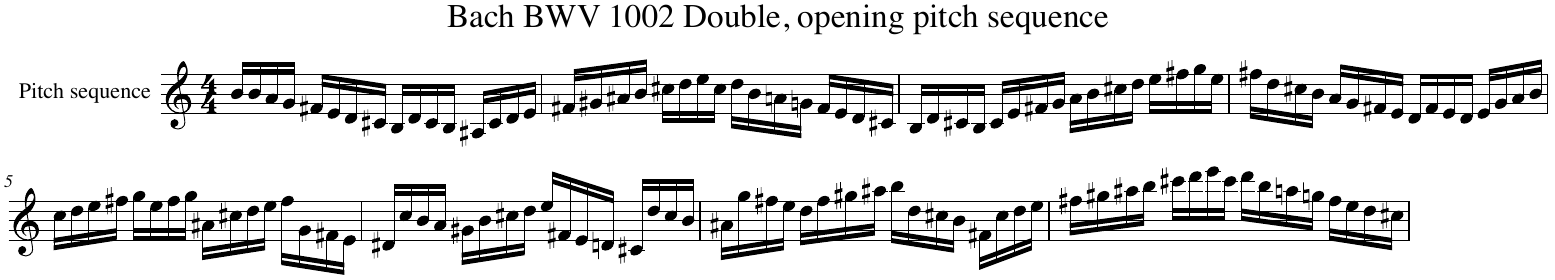}

\caption{Opening 128 source pitch events from the Double of Bach's Partita No. 1 in B minor, BWV 1002. Equal durations display the pitch-only representation}\end{figure}

The construction compares finite-order transition learners under a token budget and a maximum source-fragment constraint. The saved constrained runs use the project's Markov constraint and variable-order belief-propagation approach, with residual transition-count guidance. For order k, a context consists of the preceding k pitches. Conditional distance is the sum, over source contexts, of the absolute differences between source and replacement next-pitch probabilities, weighted by the source context frequencies. An unseen replacement row contributes a zero probability row. Joint Jensen–Shannon divergence instead compares the normalised counts of context/next-pitch pairs and therefore responds to changed context frequencies as well as changed continuations.

\begingroup\small\setlength{\tabcolsep}{4pt}\renewcommand{\arraystretch}{1.2}
\begin{longtable}{|>{\raggedright\arraybackslash}p{0.894in}|>{\raggedright\arraybackslash}p{1.431in}|>{\raggedright\arraybackslash}p{1.162in}|>{\raggedright\arraybackslash}p{0.894in}|>{\raggedright\arraybackslash}p{0.805in}|>{\raggedright\arraybackslash}p{0.894in}|}
\caption{All six saved Bach comparisons. Fragment ceilings are seven notes for constrained order-two runs and eleven for constrained order-three runs}\\\hline
\textbf{Order /\newline budget} & \textbf{Construction} & \textbf{Conditional\newline distance} & \textbf{Joint JS\newline bits} & \textbf{Longest\newline run} & \textbf{Pitch\newline vocabulary}\\\hline
\endfirsthead
\textbf{Order /\newline budget} & \textbf{Construction} & \textbf{Conditional\newline distance} & \textbf{Joint JS\newline bits} & \textbf{Longest\newline run} & \textbf{Pitch\newline vocabulary}\\\hline
\endhead
2 / 1920 & Sampling baseline & 0.2531 & 0.064 & 13 & 32/32\\\hline
2 / 1920 & Constrained & 0.2176 & 0.108 & 7 & 32/32\\\hline
3 / 1920 & Sampling baseline & 0.1837 & 0.070 & 35 & 31/32\\\hline
3 / 1920 & Constrained & 0.2504 & 0.207 & 11 & 32/32\\\hline
3 / 2560 & Sampling baseline & 0.1788 & 0.064 & 31 & 32/32\\\hline
3 / 2560 & Constrained & 0.1758 & 0.171 & 11 & 32/32\\\hline
\end{longtable}\endgroup

At order three with a 2,560-event budget, the constrained and baseline conditional distances are 0.1758 and 0.1788; joint divergences are 0.171 and 0.064 bits. Longest exact source pitch runs are eleven and thirty-one notes. Transition-type coverage is 91.9 and 91.8 percent, respectively. At the smaller 1,920-event budget, the constrained order-three run has worse conditional and joint distances than the baseline. These comparisons expose the dependence on representation, order, budget and the chosen measure of fidelity.

The metric audit recomputes diagnostics from the historical playback MIDI artifacts, splitting sequences at positive note-on gaps. It records their hashes, union-weighted conditional distance, source transition-mass coverage and synthetic-only transition mass alongside the reported metrics. The original generation configuration is not fully recoverable; the six saved runs therefore support an artifact-level comparison rather than a replicated estimate of the construction method. The selected fourth phrase is an illustration of the 2,560-event corpus, whose metrics are computed over the complete corpus.

The machine-readable record is \path{evidence/bach_metric_audit.json}, exported from \path{paper/assets/bach_metric_audit.json}. The public-domain composition supplies a concrete example of preserving a measured learning effect while altering its training sequences.

\section{Neural transfer of a delayed return}

\subsection{Task architecture and training material}

The source contains 64 synthetic melodies of 64 events over six pitches. An eight-note phrase starts at a variable position and returns after twelve to twenty-four intervening notes; duration cues mark both onsets. The 4,684-parameter learner combines a rhythm-only recurrent controller, normalised attention over earlier events, a learned copying gate, an explicit identity-copying branch and a first-order local pitch predictor. It observes rhythms and earlier pitches. Cue-phase counters, correct retrieval addresses and motif-span labels are absent from the training inputs. The loss uses ordinary next-pitch labels at every position.

Three replacement corpora each contain 256 melodies of 64 events, four times the source event budget. They are unchanged samples from an earlier cue-phase teacher, filtered by rejection of every original eight-pitch substring, including constant transpositions and irrespective of rhythm. Independent checks give maximum exact and transposed source matches of seven notes. Three equally sized ordinary-sampling corpora provide controls. The recurrent model trained on the original source is the primary comparison target; the cue-phase generator is a different fitted model and supplies a secondary target.

\subsection{Fixed training policy and evaluation}

The policy uses full-batch Adam in float64 on CPU, with gradient clipping at five and a cosine schedule from 0.005 to 0.0005 over 2,400 updates. Development follows four fixed initialisations through declared checkpoints and selects the first common horizon meeting source adequacy: at least 95 percent complete greedy return accuracy, mean joint return probability at least 90 percent, counterfactual return probability at least 90 percent, and joint probability at most 1 percent when history is limited to eight pitches. All four pass at 800 updates. Five fresh source fits also pass the validation gate. Every replacement fit uses that 800-update horizon; the last learning rate actually used is 0.003877.

The final test contains 256 fresh synthetic melodies, generated after the source adequacy, corpus and policy freezes. For the return task, each model receives the melody prefix preceding the return and the observed rhythmic sequence, then generates the eight returning pitches greedily. Complete-return accuracy requires all eight to match. Mean joint return probability measures the probability assigned to the correct eight-pitch continuation. The earlier phrase is present in the test prefix, so this evaluates the learned use of a distant phrase.

The distributional comparison uses whole 64-event sequence laws with a shared rhythm prior. Let A denote the absence of every forbidden original eight-pitch substring. The primary comparison is the source-trained recurrent teacher to each student, with both distributions globally conditioned on A.

\[d_A(C,S)=\operatorname{KL}\!\left(P_C(\cdot\mid A)\Vert P_S(\cdot\mid A)\right)/64.\]

The conditional KL equals the expected unconditioned log-likelihood ratio on accepted teacher sequences plus the base-two logarithm of the student-to-teacher admissible-mass ratio. The experiment estimates this quantity using 2,048 accepted teacher sequences and 4,096 independent normalisation draws per model; the per-event denominator is 64. Approximate 95 percent Monte Carlo bounds include normalisation uncertainty. The study also records ordinary teacher probes and the secondary cue-phase comparison. The bounds describe numerical uncertainty conditional on the fitted models, with no adjustment for later selection of successful fits.

Each fit must achieve at least 90 percent complete greedy return accuracy, mean joint return probability within five percentage points of the primary teacher, and a conditional-KL Monte Carlo upper bound at most 0.02 bits per event. The cell-level criterion requires all nine fits to pass. Fragment-excluding cell success additionally requires zero corpus violations and primary-teacher rejection of at least 5 percent. The teacher's measured rejection is 13.89 percent.

\subsection{Complete outcomes}

All nine fragment-excluding fits return all eight notes correctly on all 256 test melodies. Their mean joint return probability is 92.84 percent, against 96.89 percent for the source-trained teacher. Two fits meet every primary per-fit criterion, both on corpus safe\_4x\_s2, with seeds 794101 and 794103. The other seven fail at least one criterion, so the predeclared all-fit criterion fails. Table 10 reports all eighteen replacement fits; Table 11 gives the five fresh source-reference fits on the final test.

\begingroup\small\setlength{\tabcolsep}{4pt}\renewcommand{\arraystretch}{1.2}
\begin{longtable}{|>{\raggedright\arraybackslash}p{0.920in}|>{\raggedright\arraybackslash}p{0.701in}|>{\raggedright\arraybackslash}p{0.745in}|>{\raggedright\arraybackslash}p{0.964in}|>{\raggedright\arraybackslash}p{0.920in}|>{\raggedright\arraybackslash}p{0.920in}|>{\raggedright\arraybackslash}p{0.789in}|}
\caption{All eighteen replacement fits. Excluded denotes the fragment-excluding corpus family; numbers identify the three synthesis corpora. KL and its Monte Carlo upper bound are bits per event, conditional on source-fragment exclusion. Every fit uses the same 256 test melodies}\\\hline
\textbf{Training\newline corpus} & \textbf{Fit seed} & \textbf{Greedy\newline return \%} & \textbf{Joint return\newline probability \%} & \textbf{Conditional\newline KL} & \textbf{MC upper\newline 95 bound} & \textbf{All fit\newline criteria}\\\hline
\endfirsthead
\textbf{Training\newline corpus} & \textbf{Fit seed} & \textbf{Greedy\newline return \%} & \textbf{Joint return\newline probability \%} & \textbf{Conditional\newline KL} & \textbf{MC upper\newline 95 bound} & \textbf{All fit\newline criteria}\\\hline
\endhead
Ordinary 1 & 794101 & 86.72 & 14.06 & 0.06014 & 0.06161 & Fail\\\hline
Ordinary 1 & 794102 & 100.00 & 95.11 & 0.02176 & 0.02314 & Fail\\\hline
Ordinary 1 & 794103 & 100.00 & 89.96 & 0.01712 & 0.01835 & Fail\\\hline
Excluded 1 & 794101 & 100.00 & 88.85 & 0.01932 & 0.02063 & Fail\\\hline
Excluded 1 & 794102 & 100.00 & 94.74 & 0.02693 & 0.02843 & Fail\\\hline
Excluded 1 & 794103 & 100.00 & 93.84 & 0.01877 & 0.02007 & Fail\\\hline
Ordinary 2 & 794101 & 100.00 & 95.90 & 0.02066 & 0.02198 & Fail\\\hline
Ordinary 2 & 794102 & 100.00 & 95.99 & 0.02708 & 0.02859 & Fail\\\hline
Ordinary 2 & 794103 & 100.00 & 94.40 & 0.02197 & 0.02333 & Fail\\\hline
Excluded 2 & 794101 & 100.00 & 92.98 & 0.01498 & 0.01617 & Pass\\\hline
Excluded 2 & 794102 & 100.00 & 93.72 & 0.02528 & 0.02678 & Fail\\\hline
Excluded 2 & 794103 & 100.00 & 92.94 & 0.01651 & 0.01773 & Pass\\\hline
Ordinary 3 & 794101 & 100.00 & 89.47 & 0.01615 & 0.01735 & Fail\\\hline
Ordinary 3 & 794102 & 100.00 & 91.61 & 0.01665 & 0.01787 & Fail\\\hline
Ordinary 3 & 794103 & 100.00 & 91.80 & 0.02055 & 0.02190 & Fail\\\hline
Excluded 3 & 794101 & 100.00 & 92.91 & 0.02702 & 0.02853 & Fail\\\hline
Excluded 3 & 794102 & 100.00 & 93.55 & 0.02253 & 0.02396 & Fail\\\hline
Excluded 3 & 794103 & 100.00 & 92.01 & 0.02608 & 0.02760 & Fail\\\hline
\end{longtable}\endgroup

The two passing replacement fits have conditional KL estimates of 0.01498 and 0.01651 bits per event, with upper bounds 0.01617 and 0.01773. Their mean joint return probabilities are 92.98 and 92.94 percent. The third fit on that same corpus retains the greedy relation but exceeds the KL criterion. The successful pair was identified retrospectively on the existing evaluation; the frozen record contains no independent post-selection confirmation.

None of the nine ordinary-sampling fits meets every primary criterion. Their mean joint return probability is 84.25 percent, influenced by one poorly trained fit. None of the eighteen replacement fits passes the full secondary comparison with the cue-phase teacher. These dependent comparisons describe the observed fits and do not estimate a general advantage of rejection filtering.

\begingroup\small\setlength{\tabcolsep}{4pt}\renewcommand{\arraystretch}{1.2}
\begin{longtable}{|>{\raggedright\arraybackslash}p{0.920in}|>{\raggedright\arraybackslash}p{0.701in}|>{\raggedright\arraybackslash}p{0.745in}|>{\raggedright\arraybackslash}p{0.964in}|>{\raggedright\arraybackslash}p{0.920in}|>{\raggedright\arraybackslash}p{0.920in}|>{\raggedright\arraybackslash}p{0.789in}|}
\caption{Five fresh source-reference fits on the final test. KL and its Monte Carlo upper bound are bits per event, conditional on source-fragment exclusion. Every fit uses the same 256 test melodies}\\\hline
\textbf{Training\newline corpus} & \textbf{Fit seed} & \textbf{Greedy\newline return \%} & \textbf{Joint return\newline probability \%} & \textbf{Conditional\newline KL} & \textbf{MC upper\newline 95 bound} & \textbf{All fit\newline criteria}\\\hline
\endfirsthead
\textbf{Training\newline corpus} & \textbf{Fit seed} & \textbf{Greedy\newline return \%} & \textbf{Joint return\newline probability \%} & \textbf{Conditional\newline KL} & \textbf{MC upper\newline 95 bound} & \textbf{All fit\newline criteria}\\\hline
\endhead
Source & 794101 & 100.00 & 96.52 & 0.00772 & 0.00871 & Pass\\\hline
Source & 794102 & 100.00 & 94.28 & 0.00954 & 0.01053 & Pass\\\hline
Source & 794103 & 100.00 & 95.59 & 0.00717 & 0.00811 & Pass\\\hline
Source & 794104 & 100.00 & 97.00 & 0.01144 & 0.01253 & Pass\\\hline
Source & 794105 & 100.00 & 95.34 & 0.00856 & 0.00953 & Pass\\\hline
\end{longtable}\endgroup

Raw generated melodies from the fragment-excluding students satisfy the source-fragment check about 85.22 percent of the time, compared with 84.81 percent for ordinary-sampling students. The conditional comparison therefore concerns distributions restricted to A; the trained models can still generate excluded passages. Corpus exclusion, return-task performance and generated-output exclusion are separate measured properties.

\subsection{Contribution and reproducibility}

The behavioural result shows that replacement training sequences can carry a delayed-return relation to fresh students within this architecture. The conditional-fidelity result identifies two selected corpus/model pairs meeting the stricter probability criteria, alongside seven unsuccessful fits. The explicit copying mechanism and observed rhythms define the learning problem. The experiment adds a neural example of a surviving learning effect to the exact and approximate Markov constructions.

The frozen record is \path{experiments/neural_recurrent_stability/frozen_witness_20261016}. It contains the source and successful replacement corpus, source teacher, both passing students and a complete-study archive with unsuccessful outcomes. The development\_20261016 directory retains all eighteen replacement fits and five fresh source fits, policy selection, evaluation draws, independent audits and bitwise training replays. The protocol specifies seeds, checkpoint selection, corpus freezes, normalisation streams and all success criteria.

The accompanying evidence files include \path{neural_fit_summary.csv}, \path{neural_study_summary.json}, \path{neural_witness_result.json}, \path{neural_protocol.txt} and \path{restored_studies.json}. The last file identifies the upstream records and their SHA-256 hashes; the build script derives every displayed fit row from the saved numerical results.

\section*{References}

\begingroup\small

Jiang M, Anderson J, Gillespie J, Mayne M (2008) uShuffle: A Useful Tool for Shuffling Biological Sequences while Preserving the k-let Counts. BMC Bioinformatics 9:192. \url{https://doi.org/10.1186/1471-2105-9-192}\par

Vovelle M, Hondré E (2016) \textit{La Marseillaise}. Réseau Canopé, Futuroscope (first edition 2002). \url{https://www.reseau-canope.fr/fileadmin/user_upload/Projets/la_marseillaise/LaMarseillaise.pdf}. Accessed 19 October 2026\par

\endgroup

\end{document}